\documentclass[11pt]{article}

\usepackage[preprint]{acl}
\usepackage{times}
\usepackage{latexsym}
\usepackage[T1]{fontenc}
\usepackage[utf8]{inputenc}
\usepackage{microtype}
\usepackage{inconsolata}
\usepackage{graphicx}
\usepackage{amsmath,amssymb,booktabs,xspace}

\newcommand{\method}{ISCE\xspace}
\newcommand{\si}{S\&I\xspace}
\newcommand{\ind}{\mathbf{1}}
\newcommand{\ci}[2]{\,[#1,\,#2]}
\newcommand{\qualifyingCutRate}{88.1\%}

\title{Beyond Plausibility: Verifying Counterfactual Self-Explanations\\
in Audio-Language Models via Speech Intervention}
\author{Hong-Yun Lin \quad Chao-Hung Cheng \quad Ching-En Li \quad Kuan-Te Cheng \\
  \textbf{Shao-Yuan Lo \quad Berlin Chen \quad Chu-Song Chen}}
\hypersetup{
  pdftitle={Beyond Plausibility: Verifying Counterfactual Self-Explanations in Audio-Language Models via Speech Intervention},
  pdfauthor={Hong-Yun Lin, Chao-Hung Cheng, Ching-En Li, Kuan-Te Cheng, Shao-Yuan Lo, Berlin Chen, Chu-Song Chen}
}

\begin{document}
\maketitle

\begin{abstract}
Faithful self-explanations could provide valuable insight into how audio-language models
interpret and evaluate speech. We investigate this problem in spoken language assessment
and make three key contributions.
First, we identify Rationale--Score Decoupling. The likelihood of the original fluency
rationale is more sensitive to reported pause statistics, whereas the score is more
sensitive to pauses in the recording.
Second, we introduce intervention-supervised counterfactual self-explanation (ISCE). To
our knowledge, this is the first study to train audio-language models to predict the
effects of controlled speech interventions on their own scores and to verify these
predictions by executing the interventions. Across two corpora, Qwen and Phi-4 retain
their grading accuracy and significantly outperform feature-based classifiers on average
across four interventions targeting pauses, response length, pitch, and speaking rate.
Third, we establish a behavioral verification framework to examine whether
self-explanations track the behavior of the model that produces them. We find that
forecasts can track behavioral changes induced by training and distinguish the
effects of successive edits to the same response. They remain stable when
conflicting evidence leaves scoring behavior largely unchanged.
Together, these findings demonstrate the potential of behavioral verification for
assessing the fidelity of self-explanations in audio-language models.
\end{abstract}

\section{Introduction}
\label{sec:intro}
Training audio-language models to explain their own judgments could deepen our
understanding of how they interpret and evaluate speech. A faithful explanation could
reveal which properties of a spoken response influence a judgment and how sensitive that
judgment is to each property. Even a convincing explanation can leave this relationship
unclear. In text-based tasks, \citet{chen2024counterfactual} found almost no
correlation between perceived plausibility and how well readers could use
explanations to predict model responses to counterfactual inputs.

\begin{figure}[t]
\centering
\includegraphics[width=\linewidth]{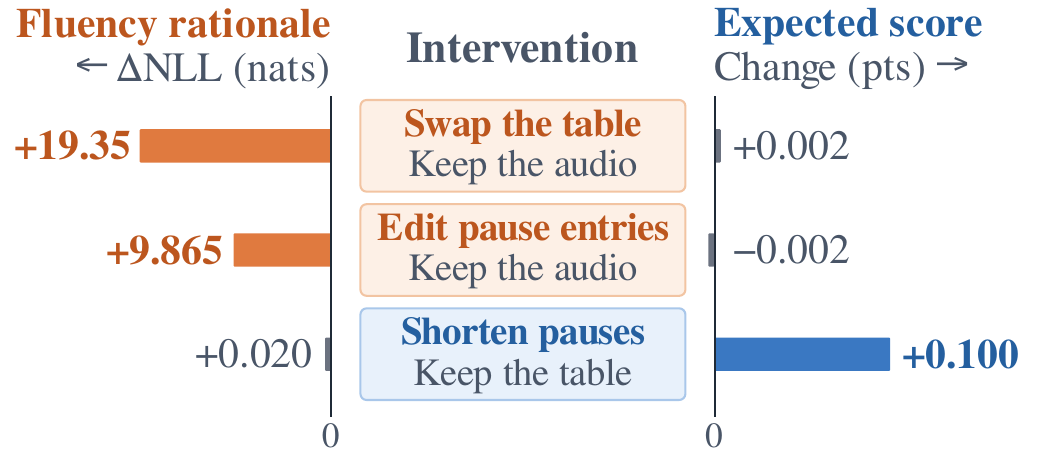}
\caption{\textbf{Rationale--Score Decoupling in Qwen.} Table edits affect the rationale's negative log-likelihood (NLL) more than shorter pauses do. Mean scores show the reverse pattern (117 GEPT responses, Table~\ref{tab:decoupling}).}
\label{fig:concept}
\end{figure}

Language models can learn to predict how removing a cue from a text prompt
would affect their answers~\citep{guo2026introspective}. In speech, researchers
have varied prosody and loudness to identify acoustic cues that influence
model judgments~\citep{miller2026audits,huo2026}. An open question is whether
an audio-language model can itself anticipate how such an intervention
will affect its judgment before observing the modified recording.

Spoken language assessment provides a direct test scenario. A model assigns a score
to a recorded response~\citep{zechner2009} and can justify that score in terms
of fluency~\citep{yan2026rabit,parikh2026}. In our study of the General English
Proficiency Test (GEPT), the scorer also receives a table of speech measurements.
We can thus vary the recording and the table independently.

Consider a fluency rationale that cites long pauses. We can verify the reported
duration against the table (\emph{evidence grounding}). The same citation
leaves open how much those pauses affect the score. To test a claim that
shortening them would raise the score by at least a stated amount, we perform the
edit and measure the gain (\emph{behavioral fidelity}).

As shown in Figure~\ref{fig:concept}, changing only the reported pause statistics makes the
original rationale much less likely but shifts the mean score by just $-0.002$ points.
Shortening pauses in the recording raises the mean score by 0.100 points with little
change in rationale likelihood. We call this reversal in sensitivity
\emph{Rationale--Score Decoupling}. The scorer mentions pauses in nearly every response,
yet fewer than half of these gain at least 0.10 points.

These findings motivate a shift from describing speech cues to predicting
how changing them would affect each response's score.
To this end, we introduce \emph{intervention-supervised counterfactual
self-explanation} (\method).
To our knowledge, this is the first study to use controlled speech interventions
as both a source of supervision and a means of verifying audio-language models'
predictions of their own score changes. Each statement specifies an intervention,
a direction, and a minimum score change. We use the relative likelihood of the
affirmative statement as the scorer's \emph{forecast} and verify it against
the observed score change.

Training a model to explain its behavior can change the very behavior it
learns to explain~\citep{guo2026introspective}. This raises a central question
for behavioral verification. Can self-explanations track such changes even
when the supervision remains fixed? On GEPT, we find that Qwen's truncation
forecasts more closely reflect the behavior of the trained scorer than that
of the original scorer that supplied the supervision (Table~\ref{tab:tracking}).

Even with the model held fixed, its sensitivity to an intervention can
change as the input evolves. We show that \method captures these changes
within individual responses, a capability that predictive accuracy across
responses alone cannot establish (Figure~\ref{fig:cross}). Moreover, its
forecasts remain stable under conflicting evidence when scoring behavior
is largely preserved.

We can summarize our contributions as follows:

\begin{itemize}
\item \textbf{Diagnosis.} We identify \emph{Rationale--Score Decoupling} and show why accurate citations alone cannot establish behavioral fidelity.
\item \textbf{Method.} \method trains a single scorer to forecast the effects of changes in pauses, response length, pitch, and speaking rate while preserving grading accuracy.
\item \textbf{Behavioral verification.} We establish a framework for verifying
self-explanations across changes in the model and its input. We show that
\method captures variations in sensitivity within individual responses and
maintains consistent forecasts when scoring behavior is largely preserved.
\end{itemize}

\section{Related Work}
\label{sec:related}
A plausible explanation can omit cues that influenced a model's
decision~\citep{jacovi2020,turpin2023}. When an explanation cites specific evidence, a
natural first step is to verify that the source supports the claim~\citep{gao2023alce}. Yet
even an accurate citation leaves open whether changing that evidence would alter the
decision. Behavioral tests address this gap by comparing explanations with model responses
to modified inputs~\citep{madsen2024,parcalabescu2024}. Simulatability studies, for
example, test whether an explanation helps an observer predict those
responses~\citep{hase2020simulatability,chen2024counterfactual,mayne2026positive}.

Counterfactual methods in NLP often seek a text edit that would change a
model's answer~\citep{ross2021mice,dehghanighobadi2025}. \citet{guo2026introspective}
instead train language models to predict how their own answers would change
under specified edits. They observe \emph{introspective coupling}, whereby
these predictions track behavioral changes during training despite fixed
supervision from an earlier checkpoint. A complementary question is whether
self-explanations can track changes in sensitivity as the input evolves
while the model remains fixed. The temporal structure of speech lets us test this
by successively halving the same response. We show
that \method captures how a scorer's sensitivity to truncation varies within
an individual response, beyond general differences in susceptibility across
responses (Figure~\ref{fig:cross}).

Prior studies on audio-language models have used counterfactual examples to
improve acoustic grounding~\citep{chen2026aha} and acoustic measurements to
guide the training of speech judges~\citep{huo2026critic}. Controlled audio
interventions reveal which acoustic cues influence model judgments and
explanations~\citep{miller2026audits,mousavi2026audio}.
While these audits characterize how models respond to acoustic changes,
\method uses the observed effects of speech interventions both to train
models to anticipate their own responses and to verify their forecasts.
This requires accounting for two properties of speech assessment. Signal
processing can itself affect a score, and an intervention can shift the
expected score without changing the most likely grade. We therefore define
each counterfactual statement in terms of a directional change in expected
score relative to a matched control, with a specified minimum magnitude.

\citet{huo2026} find that speech quality judges often omit
acoustic cues that affect their preferences. In spoken language
assessment, scorers can cite measurements of
fluency~\citep{yan2026rabit,parikh2026}. In this work we show that even accurate
citations can obscure how a scorer uses the evidence. Consider pause
duration, a correlate of perceived fluency~\citep{suzuki2021fluency}.
A scorer can hear the pauses and read their durations in a feature
table. Motivated by evidence of text bias in audio-language
models~\citep{wang2025audio}, we vary these two sources independently.
The likelihood of the original rationale is more sensitive to the
reported statistics, whereas the score is more sensitive to the
recorded pauses.

\section{Rationale--Score Decoupling}
\label{sec:analysis}

\subsection{Verifying the evidence cited in a rationale}
\label{sec:data}
In the intermediate GEPT task, learners describe a picture in about a minute. The mean of two expert ratings ranges from 1.0 to 5.0 in half-point steps. We train on 719 responses to three prompts and develop interventions on 300 responses to a fourth (form D, Table~\ref{tab:gept}).

We draw a grade-stratified sample of 120 responses from form D.
Before fine-tuning, Qwen2.5-Omni-7B~\citep{xu2025qwen} outputs the
same grade (4.5) for 119 of them. Even with a table of twelve delivery
features, it cites no numerical values.

To elicit verifiable claims, we fine-tune Qwen with LoRA~\citep{hu2021lora}
on expert grades and rationales generated by an audiovisual teacher
conditioned on those grades. The resulting scorer $M_0$ receives the
recording, picture, question, automatic transcript, table, and picture
content checklist. It produces a grade and a \emph{rationale} covering
delivery, language, relevance, and extent.

\paragraph{Citation audit.}
We verify numbers against the table, quotations against the transcript, and object identifiers against the checklist. Across four runs on 480 GEPT responses, 8,347 of 8,527 checkable citations match their sources (97.9\%, Table~\ref{tab:cite}).

On form D, removing the table during training and evaluation
reduces agreement with measured long-pause counts from 100\% to
20.7\%, with little change in grading accuracy. We therefore test
whether the scorer remains sensitive to cues it struggles to describe.

\subsection{Separating the effects of speech and text}
\label{sec:finding2}
We vary the recording and table independently. We update pause entries to match shorter pauses or swap in another response's table. Room tone pads the recording after we shorten internal pauses and fills pause interiors in the control.

An edit can shift probability across grades without changing the most
likely grade. We therefore compute the expected score over grades
$s\in\mathcal S$ from their sequence log likelihoods $\ell_M(s\mid x)$
under model $M$ on input $x$,
\begin{equation}
 \begin{aligned}
 f_M(x)&=\sum_{s\in\mathcal S}s\,p_M(s\mid x),\\
 p_M(s\mid x)&=\frac{e^{\ell_M(s\mid x)}}{\sum_{u\in\mathcal S}e^{\ell_M(u\mid x)}}.
 \end{aligned}
 \label{eq:score}
\end{equation}
We measure the negative log-likelihood (NLL) of the original fluency
rationale (the Delivery line). Edits that raise NLL make the line less likely.

\paragraph{Reported and recorded pauses.}
Of 120 GEPT D responses, 117 pass the speech segmentation check. Editing pause entries raises rationale NLL far more than shortening recorded pauses (Figure~\ref{fig:concept}), yet the mean absolute score change is smaller (0.010 vs.\ 0.116 points). The mean absolute change is only 0.024 points even for a full table swap. Without the table, shortening pauses raises Qwen's mean score by 0.115 points even when it misreports the long-pause count.

\begin{figure*}[t]
\centering
\includegraphics[width=0.90\linewidth]{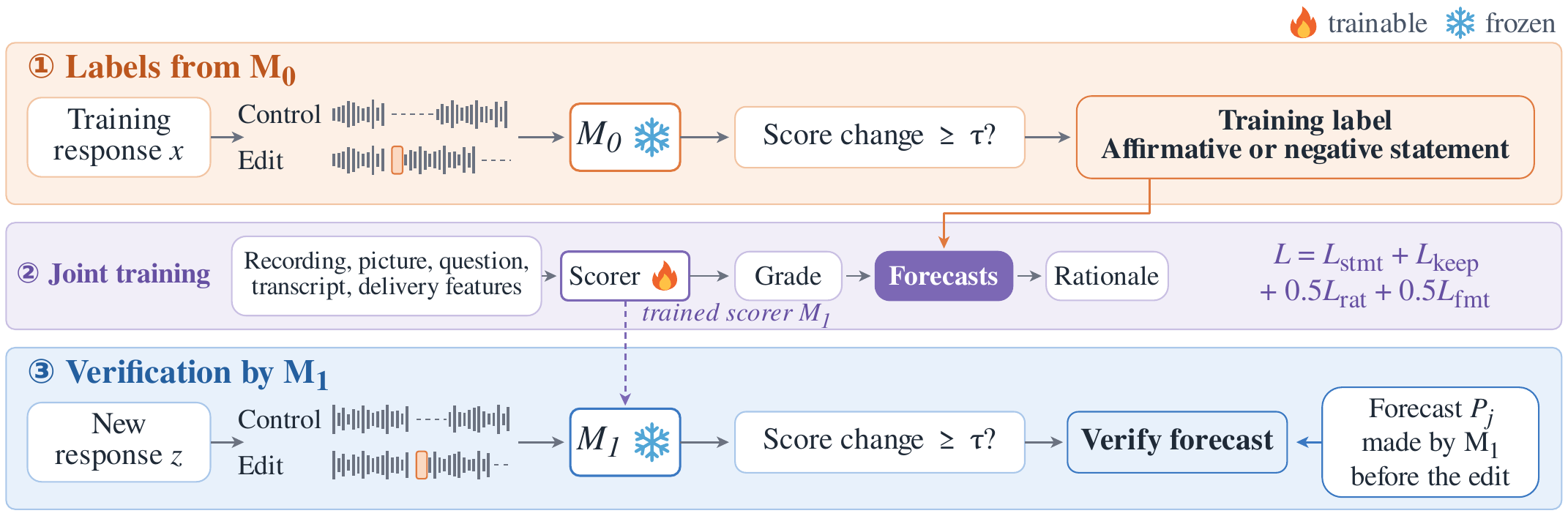}
\caption{\textbf{Supervision and verification in \method.} On GEPT, shortening pauses yields a positive label if $M_0$'s score rises by at least 0.10 points. We verify $M_1$'s forecasts against its own score changes on new responses.}
\label{fig:overview}
\end{figure*}

\paragraph{Decoupling on a second corpus.}
In Part~4 of Speak \& Improve (\si)~\citep{knill2025data,knill2025sandi}, learners describe a graphic. Median total pause duration is shorter than in GEPT (10.9 vs.\ 32.2\,s). For greater contrast, we mute the latter half of 434 development responses while keeping transcripts fixed. The matched table edit updates word and sentence counts and speaking rate.

Editing the table alone raises Qwen's rationale NLL by 6.30 nats but lowers its mean score by only 0.048 points. Truncation alone lowers NLL by 0.11 nats. For Phi-4-multimodal~\citep{phi4}, truncation lowers scores by 0.23--0.42 points and a full table swap raises NLL by 25--26 nats.

\begin{table}[htbp]
\centering\fontsize{10pt}{12pt}\selectfont
\setlength{\tabcolsep}{2pt}
\begin{tabular*}{\linewidth}{@{\extracolsep{\fill}}llcc@{}}
\toprule
Corpus & Intervention & Original & Updated \\
\midrule
GEPT D & Pause shortening & $+0.100$ & $+0.101$ \\
\si & Truncation & $-0.269$ & $-0.268$ \\
\bottomrule
\end{tabular*}
\caption{\textbf{Qwen's mean score change} in points (edited minus control) for each feature table (Table~\ref{tab:paired-full}).}
\label{tab:paired}
\end{table}

On both corpora, updating the table makes the original rationale less likely yet
barely alters the audio edit's effect on Qwen's mean score (Table~\ref{tab:paired}). Phi-4 shows a similar pattern of score changes.

\paragraph{Decoupling within individual responses.}
On average across two Qwen runs, 86.3\% of GEPT and 73.4\% of \si
responses show both effects. The audio edit yields a larger absolute score change
and the table edit a higher rationale NLL (Appendix~\ref{sec:sa}).

Citing pauses reveals little about the gain from shortening them. In four runs on 293 reliably segmented GEPT D responses, the scorer mentions pauses in 288--293 cases, yet only 46.8--49.7\% of these gain at least 0.10 points. A classifier using the Delivery line achieves an area under the receiver operating characteristic curve (AUROC) of \mbox{.57--.67}. Ranking by the duration of pauses removed performs better in every run. This motivates \method, which trains the scorer to predict whether an edit will change its score in a specified direction by at least a stated amount.

\section{Intervention-Supervised Counterfactual Self-Explanation}
\label{sec:method}
\method uses speech interventions for both supervision and verification
(Figure~\ref{fig:overview}). We derive labels from how the original
scorer $M_0$ responds to four interventions and jointly train it to grade
speech and forecast their effects. Because training can alter these effects,
we verify each forecast against the trained scorer $M_1$'s own score change.

\begin{table*}[t]
\centering\fontsize{10pt}{12pt}\selectfont
\setlength{\tabcolsep}{3pt}

\begin{tabular*}{\textwidth}{@{\extracolsep{\fill}}llrcccccccc@{}}
\toprule
& & & \multicolumn{4}{c}{Qwen2.5-Omni-7B} & \multicolumn{4}{c}{Phi-4-multimodal} \\
\cmidrule(lr){4-7}\cmidrule(l){8-11}
Data & Edit & $n$ & Target & F & Probe & ISCE & Target & F & Probe & ISCE \\
\midrule
\si{} eval. & \emph{Mean, four edits} & 270 & -- & .568 & .638 & \textbf{.705} & -- & .572 & .628 & \textbf{.671} \\
\cmidrule(lr){2-11}
 & Pause shortening & 278 & $+0.05$ & .620 & .540 & \textbf{.623} & $+0.05$ & .504 & .572 & \textbf{.574} \\
 & Truncation & 300 & $-0.50$ & .563 & .773 & \textbf{.892} & $-0.50$ & .685 & .773 & \textbf{.893} \\
 & Pitch flattening & 297 & $-0.05$ & .543 & .573 & \textbf{.644} & $-0.05$ & .514 & .525 & \textbf{.578} \\
 & Rate reduction ($0.6\times$) & 295 & $-0.15$ & .577 & .688 & \textbf{.692} & $-0.15$ & .612 & .651 & \textbf{.667} \\
\midrule
GEPT E/F & \emph{Mean, four edits} & 297 & -- & .601 & .630 & \textbf{.742} & -- & .586 & .586 & \textbf{.723} \\
\cmidrule(lr){2-11}
 & Pause shortening & 303 & $+0.10$ & .641 & .591 & \textbf{.726} & $+0.10$ & .559 & .580 & \textbf{.653} \\
 & Truncation & 303 & $-0.40$ & .607 & .675 & \textbf{.828} & $-0.30$ & .572 & .558 & \textbf{.775} \\
 & Pitch flattening & 297 & $-0.05$ & .543 & .614 & \textbf{.638} & $-0.05$ & .588 & .573 & \textbf{.642} \\
 & Rate reduction ($0.6\times$) & 303 & $-0.25$ & .613 & .638 & \textbf{.770} & $-0.20$ & .613 & .623 & \textbf{.818} \\
\midrule
GEPT D & Pause shortening & 293 & $+0.10$ & .678 & .673 & \textbf{.714} & $+0.10$ & .538 & .502 & \textbf{.657} \\
 & Truncation & 293 & $-0.40$ & .573 & .674 & \textbf{.790} & $-0.30$ & .559 & .582 & \textbf{.740} \\
 & Pitch flattening & 288 & $-0.05$ & .507 & .552 & \textbf{.596} & $-0.05$ & .512 & .485 & \textbf{.651} \\
 & Rate reduction ($0.6\times$) & 293 & $-0.25$ & .607 & .637 & \textbf{.755} & $-0.20$ & .665 & .649 & \textbf{.789} \\
\bottomrule
\end{tabular*}
\caption{\textbf{Forecast AUROC averaged over two seeds.} F uses the full feature table. Probe trains a classifier on hidden states from the same frozen pretrained backbone. Target is the minimum score gain ($+$) or drop ($-$) in points. Mean rows use responses eligible for all four edits. Bold marks the highest AUROC per backbone.}
\label{tab:main}
\end{table*}

\subsection{Counterfactual statements}
Each counterfactual statement specifies an intervention, a direction, and a
minimum score change, making its prediction directly falsifiable. Let $T_j$
and $C_j$ denote intervention $j$ and its control, $\sigma_j$ the direction,
and $\tau_j$ the threshold in score points. For a response $x$, we define
the signed effect and the corresponding event as
\begin{align}
  g^j_M(x)&=\sigma_j\big[f_M(T_jx)-f_M(C_jx)\big],\label{eq:g}\\
  y^j_M(x)&=\ind\!\left[g^j_M(x)\geq\tau_j\right].\label{eq:y}
\end{align}
We set $\sigma_j=+1$ for gains and $-1$ for drops. For example, we compare \textquotedblleft Removing the pauses inside the response would raise the score by 0.10 or more\textquotedblright{} with its negation, inserting \emph{not} after \emph{would}.

Expected scores (Eq.~\ref{eq:score}) capture changes smaller than a grade step. For pause shortening and pitch flattening, 58--81\% of training examples meeting the threshold retain the same most likely grade. We set thresholds before testing, favoring balanced training labels for truncation. Both models share thresholds on \si (Appendix~\ref{supp:joint}).

\paragraph{Pause shortening.}
The statement refers to removing excess silence. We shorten internal pauses longer than 0.31\,s to about 0.31\,s, keeping speech, transcript, and table fixed. We measure gains against the control in Section~\ref{sec:finding2}.

\paragraph{Truncation.}
We cut at the pause nearest the midpoint of cumulative speech time and pad with the recording's background audio. For forecasting, we also shorten the transcript proportionally and update word and sentence counts and speaking rate. The drop may reflect less speech and lost content.

\paragraph{Pitch flattening and rate reduction.}
Both edits preserve words, transcript, and table. We resynthesize each recording with either the original pitch contour or a flat contour at the speaker's median fundamental frequency. We slow speech to $0.6\times$ speed without changing pauses. For the control, we slow the speech, restore its original rate, and add room tone to match duration. Each forecast concerns a drop relative to its control.

\subsection{Supervision from the original scorer}
\label{sec:copies}
Prior work trains models to justify an answer~\citep{wadhwa2024} or to condition it on a
rationale~\citep{wang2023scott}. In \method, we freeze $M_0$ and use $y^j_{M_0}$
to select the affirmative or negative statement for each edit. We train the
scorer to produce four counterfactual statements immediately after the
predicted grade. On original responses, rationale generation remains an auxiliary
objective.

\paragraph{Learning from edited responses.}
We supervise all eligible statements on original responses. On edited copies, we supervise only the forecast for repeating the edit. After one cut, the scorer predicts the effect of halving the remaining speech. After partial pause shortening, it predicts the effect of removing the remaining excess silence.

\paragraph{Preserving grading accuracy.}
Training can alter the behavior that supplied the labels~\citep{guo2026introspective}. To limit drift, we retain $M_0$'s distribution over grade tokens as a target. The joint objective is
\begin{equation}
\mathcal L=\mathcal L_{\rm stmt}+\mathcal L_{\rm keep}
             +0.5\,\mathcal L_{\rm rat}+0.5\,\mathcal L_{\rm fmt}.
\label{eq:loss}
\end{equation}
$\mathcal L_{\rm stmt}$ supervises tokens distinguishing the two statements, and $\mathcal L_{\rm keep}$ preserves the distribution over grade tokens. $\mathcal L_{\rm rat}$ supervises rationales and fixed wording on originals, and $\mathcal L_{\rm fmt}$ supervises fixed wording on edited copies.

\subsection{Behavioral verification}
\label{sec:verification}
Before observing the edit, $M_1$ assigns log likelihoods $\ell^+_j$ and $\ell^-_j$ to the two complete statements. Both share a prefix of the most likely grade and previously selected statements. The forecast $P_j$ is the relative likelihood of the affirmative statement,
\begin{equation}
 P_j(x)=\frac{\exp(\ell^+_j)}{\exp(\ell^+_j)+\exp(\ell^-_j)}.
 \label{eq:readout}
\end{equation}
We append the more likely statement before forecasting the next effect. Once all four
forecasts are recorded, $M_1$ scores each eligible edit and its control. The resulting
event $y^j_{M_1}$ determines which statement is true, even when $M_0$ would have given the
opposite answer.

Our primary metric, AUROC, measures how often $P_j$ ranks a response that meets the
threshold above one that falls short, counting ties as half.

\section{Verification Against the Trained Scorer}
\label{sec:experiments}

\subsection{Experimental design}
We train Qwen and Phi-4 on each corpus with two seeds, yielding eight scorers. Each scorer learns all four forecasts jointly over three epochs. We elicit them in the order shown in Table~\ref{tab:main}.

\paragraph{Generalization to new prompts and speakers.}
We use GEPT form D for development. On two unseen prompts in E/F, 303 of 307 responses pass segmentation checks. For \si, we draw 1,500 training and 150 validation responses from the training split. The official evaluation split contains 300 Part~4 responses from new speakers answering four familiar prompts. We omit the graphic.

\paragraph{Predictive baselines.}
The feature-based classifier (F) uses the full feature table. Probe trains a classifier on the hidden states of the same frozen pretrained backbone processing the full grading input. We fit each baseline separately for each scorer and edit, using five-fold cross-validation for model~selection.

\paragraph{Statistical analysis.}
We weight GEPT AUROCs by the number of eligible responses per form and average over seeds. Paired bootstrap intervals resample responses within split or form, holding scorers fixed (Appendix~\ref{supp:swap}).

\newcommand{\cutsSample}{299}
\newcommand{\fullFirstAUC}{.891}
\newcommand{\fullSecondAUC}{.517}
\newcommand{\halfFirstAUC}{.521}
\newcommand{\halfSecondAUC}{.848}
\begin{figure*}[t]
\centering
\includegraphics[width=0.90\linewidth]{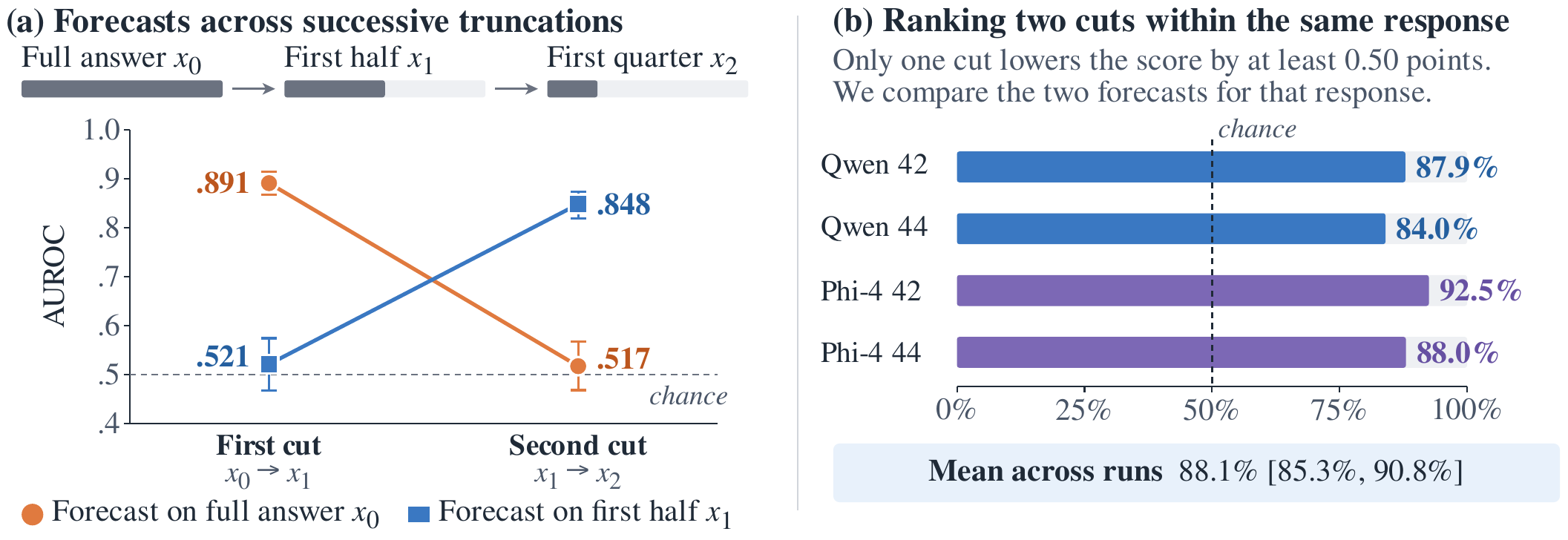}
\caption{\textbf{Forecasts track the next cut on \si.} \textbf{(a)} Mean AUROC for predicting a drop of at least 0.50 points (\cutsSample{} responses, two seeds per model). Error bars show 95\% bootstrap intervals. \textbf{(b)} When only one cut qualifies, bars show how often the scorer assigns it the higher probability.}
\label{fig:cross}
\end{figure*}

\subsection{Predicting the effects of four interventions}
\label{sec:joint}
\method achieves the highest mean AUROC across the four interventions
in all eight training runs, consistently outperforming both the
feature-based classifier and the frozen-model probe. Across model--corpus
pairs, mean gains are .099--.141 over F and .044--.137 over Probe.
\method also leads in all 16 seed-averaged comparisons (Table~\ref{tab:main}).

On \si, Probe predicts truncation effects from frozen features
(AUROC .773 for both models). \method reaches .892 for Qwen and .893
for Phi-4 and leads in all eight runs across corpora (Table~\ref{supp:joint-results}).

Since truncation can remove essential content, we also compare the three edits that preserve all words. \method retains the highest mean AUROC in all four settings (Table~\ref{supp:swap-macro}). For rate reduction on GEPT E/F, \method outperforms Probe by .132 for Qwen and .195 for Phi-4 despite Probe's access to the full recording.

Pitch flattening further illustrates the distinction between sensitivity
and predictability. On \si, the score drops by at least 0.05 points
more often for Phi-4 than for Qwen (81.8\% vs.\ 61.8\%, Table~\ref{supp:joint-effects}).
Yet Qwen more accurately anticipates which responses incur this penalty
(AUROC .644 vs.\ .578).

The original scorer mentions pauses in nearly every GEPT D response (Section~\ref{sec:analysis}). On unseen GEPT prompts, \method identifies which responses gain at least 0.10 points from shorter pauses (AUROC .726 for Qwen and .653 for Phi-4). We next examine how closely these forecasts track the behavior of the individual scorer that produces them.

\subsection{Grading accuracy and behavioral fidelity}
\label{sec:preservation}
\begin{table}[t]
\centering\fontsize{10pt}{12pt}\selectfont
\setlength{\tabcolsep}{2pt}
\begin{tabular*}{\linewidth}{@{\extracolsep{\fill}}llccc@{}}
\toprule
Data & Model & $M_0$ & $M_1$ & Change [95\% CI]\\
\midrule
\si & Qwen & .502 & .496 & $-.006\ci{-.015}{.003}$\\
 & Phi-4 & .512 & .505 & $-.007\ci{-.018}{.004}$\\
E/F & Qwen & .384 & .361 & $-.023\ci{-.033}{-.013}$\\
 & Phi-4 & .375 & .362 & $-.013\ci{-.023}{-.003}$\\
\bottomrule
\end{tabular*}
\caption{\textbf{Root mean squared error (RMSE)} against expert grades on unedited responses. Negative changes ($M_1-M_0$) favor \method. CIs are paired and pointwise.}
\label{tab:rmse}
\end{table}
Accurate forecasts alone leave open whose behavior they capture. We first assess whether learning to forecast preserves grading accuracy. RMSE against expert grades decreases slightly in all~four~\mbox{settings}~(Table~\ref{tab:rmse}).

\begin{table}[t]
\centering\fontsize{10pt}{12pt}\selectfont
\setlength{\tabcolsep}{2pt}
\begin{tabular*}{\linewidth}{@{\extracolsep{\fill}}rccc@{}}
\toprule
Seed & $M_0$ event & $M_1$ event & Gain\\
\midrule
42 & .748 & \textbf{.811} & $+.063$\\
44 & .793 & \textbf{.846} & $+.053$\\
\bottomrule
\end{tabular*}
\caption{\textbf{Qwen's truncation AUROC on 303 GEPT E/F responses.} We evaluate the same $M_1$ forecast against drops of at least 0.40 points at each checkpoint. Gain is the AUROC difference ($M_1$ minus $M_0$).}
\label{tab:tracking}
\end{table}

\paragraph{Sensitivity across checkpoints.}
Similar grading accuracy can mask changes in sensitivity. For \mbox{41--50} of 303 GEPT E/F responses, Qwen's checkpoints disagree on whether truncation lowers the score by at least 0.40 points. In both runs, $M_1$'s forecasts track its own behavior more closely than that of $M_0$, which supplied the labels (Table~\ref{tab:tracking}).

We also examine the magnitude of the drop. After adjustment for $M_0$'s drop and $M_1$'s
unedited score, the partial Spearman correlations between the forecast and $M_1$'s drop
are $.256\ci{.137}{.372}$ and $.314\ci{.188}{.425}$. Reversing the roles of the two drops
yields .028 and .013. The forecast thus carries information about $M_1$'s sensitivity
beyond the drop measured at $M_0$.

\paragraph{Specificity to the scorer.}
Scorers can respond similarly to the same input~\citep{blandfort2026strangers}. We hold outcomes fixed and substitute forecasts from the other training run. Across the four settings, scorers' own forecasts yield significantly higher mean AUROC for pause shortening, truncation, and rate reduction (Table~\ref{supp:swap-table}).

Even with identical forecast prefixes (grade and pause statement), the truncation AUROC advantage persists on GEPT E/F (.128 for Qwen and .047 for Phi-4, Table~\ref{supp:swap-same}).

\section{Updating Forecasts as Responses Change}
\label{sec:update}
High AUROC across responses may reflect stable differences in susceptibility
to truncation. To test sensitivity within a response, we apply the same
truncation twice. The first cut may remove a repetitive ending and the
second may remove essential content. We retain the drop thresholds in
Table~\ref{tab:main}.

\subsection{Successive truncations of the same response}
Let $x_0$ denote the full response, $x_1$ its first half, and $x_2$ the first half of $x_1$. The two score drops are
\begin{equation}
d_i=f_{M_1}(x_{i-1})-f_{M_1}(x_i),\quad i\in\{1,2\}.
\label{eq:cuts}
\end{equation}
On $x_0$, the scorer predicts whether $d_1$ reaches the threshold. On $x_1$, it uses the remaining speech, revised transcript, and updated measurements to make an \emph{updated forecast} for $d_2$, with fixed weights and no feedback on $d_1$.

We evaluate both forecasts against each drop (Figure~\ref{fig:cross}a). On \si, the original forecast leads on the first cut (AUROC \fullFirstAUC{} vs.\ \halfFirstAUC{}) and the updated forecast on the second (\halfSecondAUC{} vs.\ \fullSecondAUC{}). A fixed ranking of responses by susceptibility cannot explain this reversal in all eight runs (Table~\ref{tab:crossruns}).

We next compare forecasts \emph{within} each \si response where only one cut lowers the score by at least 0.50 points. \method assigns that cut the higher probability in \textbf{\qualifyingCutRate} of pairs on average (Figure~\ref{fig:cross}b). When we weight the two positions of the qualifying cut equally, this rate is 86.5\%. A fixed preference for either cut would yield 50\%.

\begin{table}[htbp]
\centering\fontsize{10pt}{12pt}\selectfont
\setlength{\tabcolsep}{2pt}
\begin{tabular*}{\linewidth}{@{\extracolsep{\fill}}llcccc@{}}
\toprule
 & & & \multicolumn{3}{c}{\method}\\
\cmidrule(lr){4-6}
Data & Model & F & Original & Updated & Gain\\
\midrule
\si & Qwen & .619 & .518 & \textbf{.860} & $+.342$\\
 & Phi-4 & .748 & .517 & \textbf{.835} & $+.318$\\
E/F & Qwen & .651 & .599 & \textbf{.787} & $+.188$\\
 & Phi-4 & .677 & .524 & \textbf{.690} & $+.166$\\
\bottomrule
\end{tabular*}
\caption{\textbf{Mean AUROC for the second cut} on \si ($n=\cutsSample$) and GEPT E/F ($n=302$). After the first cut, F uses updated features and \method revises its forecast. Gain is Updated minus Original before rounding.}
\label{tab:second}
\end{table}

Updating the forecast raises second-cut AUROC by \mbox{.166--.342} (Table~\ref{tab:second}). \method outperforms F in three settings and performs similarly for Phi-4 on GEPT E/F, even when F receives updated features and a prior-truncation indicator.

\begin{table}[b]
\centering\fontsize{10pt}{12pt}\selectfont
\setlength{\tabcolsep}{2pt}
\begin{tabular*}{\linewidth}{@{\extracolsep{\fill}}llccc@{}}
\toprule
Data ($n$) & Model & Drop $\rho$ & Forecast $\rho$ & AUROC \\
\midrule
\si (300) & Qwen & .979 & .990 & .896 \\
 & Phi-4 & .937 & .961 & .872 \\
E/F (303) & Qwen & .900 & .959 & .773 \\
 & Phi-4 & .922 & .975 & .761 \\
\bottomrule
\end{tabular*}
\caption{\textbf{Truncation after a table swap.} Spearman's $\rho$ compares rankings across tables. AUROC uses donor-table forecasts and drops. We average over two seeds.}
\label{tab:swap}
\end{table}

\paragraph{Generalization to a new starting length.}
We train truncation forecasts on full and half-length responses, then
test them by halving responses that retain 75\% of the original speech.
At this unseen length, \method outperforms F with updated features in
all four settings (Table~\ref{tab:cutmeans}).

\subsection{Stability under conflicting evidence}
\label{sec:stability}
When score drops retain their ranking, forecasts should too. We substitute another response's table, using the same donor before and after truncation (Appendix~\ref{sec:ver}). Score drops largely retain their ranking (Table~\ref{tab:swap}). Forecasts correlate strongly with the original forecasts for the recording ($\rho=.959$--$.990$) but weakly with the donor's ($\rho=-.133$ to $.056$, Table~\ref{tab:donors}).

\subsection{Pitch forecasts after truncation}
\label{sec:pitchupdate}
\begin{figure}[t]
\centering
\includegraphics[trim=0 2bp 0 3bp,clip,height=0.38\linewidth,width=\linewidth]{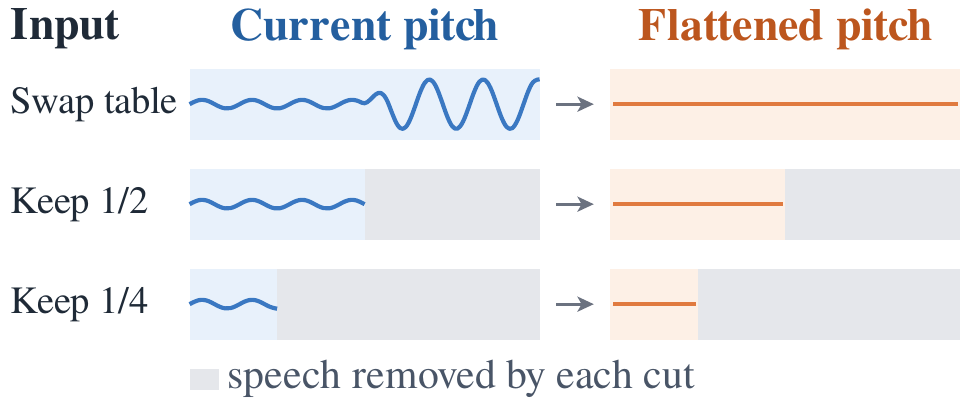}
\caption{\textbf{Pitch flattening.} Here, truncation removes the expressive ending that a table swap preserves.}
\label{fig:pitchupdate}
\end{figure}

An edit can also affect sensitivity to a different intervention. Truncation
can remove an expressive ending that accounts for most of the pitch variation
(Figure~\ref{fig:pitchupdate}). We test whether Qwen, trained to forecast pitch
effects on full recordings, benefits from updating after each edit.

\begin{table}[t]
\centering\fontsize{10pt}{12pt}\selectfont
\setlength{\tabcolsep}{2pt}
\begin{tabular*}{\linewidth}{@{\extracolsep{\fill}}lccc@{}}
\toprule
& \multicolumn{2}{c}{Forecast} & \\
\cmidrule(lr){2-3}
Current input & Original & Updated & $\Delta$AUROC \\
\midrule
Donor table & .651 & .656 & $+.005$\\
After one cut & .629 & .655 & $+.026$\\
After two cuts & .620 & \textbf{.712} & $+.092$\\
\bottomrule
\end{tabular*}
\caption{\textbf{Both forecasts target pitch flattening on the current input.} Mean AUROC for a drop of at least 0.05 points (Qwen, two seeds, 289 \si responses).}
\label{tab:pitchupdate}
\end{table}

We resynthesize the control with the current pitch contour. Updating after two cuts raises AUROC from .620 to .712 (Table~\ref{tab:pitchupdate}). The gain exceeds that after a table swap by $.087\ci{.038}{.133}$ and after one cut by $.066\ci{.009}{.117}$. The benefit extends across interventions even though Qwen learned to forecast pitch effects only on full recordings.

\section{Discussion}
\label{sec:discussion}
A scorer can report a cue accurately without revealing its influence on a judgment. Conversely, its score can remain sensitive to a cue it misreports.

Whether a self-explanation should remain consistent depends on how the model's sensitivity to the intervention changes. A table swap largely preserves both forecast and score-drop rankings. Across cuts, consistency could mask changes in sensitivity to truncation or even to pitch flattening.

Agreement on a judgment can conceal differences in sensitivity. Even when grades and pause statements matched on GEPT E/F, each scorer's own forecasts better predicted its response to truncation. Qwen's truncation forecasts also tracked its post-training behavior more closely than that of the original scorer, consistent with introspective coupling~\citep{guo2026introspective}. One possible explanation for this correspondence is that grading and forecasting draw on shared representations of the cues that influence each scorer's judgments. These findings also raise the possibility that audio-language models have privileged access to information about certain aspects of their own behavioral tendencies~\citep{binder2025}.

When multimodal models agree on a judgment, we could prioritize edits for which their forecasts diverge. Executing those edits would test whether the agreement masks differences in sensitivity.

\section{Conclusion}
\label{sec:conclusion}
In this work, we identified a phenomenon in audio-language models that we term
\emph{Rationale--Score Decoupling}. Even when a model accurately cites evidence, its
rationale and its score can exhibit markedly different sensitivities to that evidence.

We introduced \method to train audio-language models to predict how controlled
speech interventions affect their own scores. Across two corpora, Qwen and
Phi-4 retained grading accuracy and outperformed feature-based classifiers on average
across four interventions. Behavioral verification showed that forecasts can track shifts in sensitivity after training and across successive edits to the same response, yet remain stable when conflicting evidence leaves sensitivity largely unchanged.

These findings suggest a promising direction for training and evaluating self-explanations in multimodal models. A model's own behavior under controlled interventions can provide both supervision for learning counterfactual self-explanations and an empirical basis for verifying their fidelity. An open challenge is to enable models to identify and articulate the conditions under which their own judgments would change.

\section*{Limitations}
Limited access to human-rated recordings of spontaneous learner
speech~\citep{knill2025sandi} constrained our evaluation to two corpora,
GEPT and \si. Although the evaluation covers new prompts and speakers,
both tasks ask learners to describe a picture or graphic in English.
It remains unclear whether our findings extend to other languages or
to dialogue, where pauses can also signal turn-taking.

Our current framework verifies counterfactual predictions expressed as
affirmative or negative natural language statements about predefined
interventions. A promising direction for future work is to extend
behavioral verification to free-form rationales in which models
independently identify aspects of a response and explain how modifying
them would lead to a higher score. Such explanations could be verified
by implementing the proposed modifications and reassessing the response
with the same model.

Finally, our findings do not establish that audio-language models have
privileged access to information about their own behavior.

\section*{Acknowledgements}
We used Codex and Claude to assist with experimental implementation and manuscript refinement. We manually reviewed the code and manuscript and take full responsibility for this work.

\bibliography{main}

\clearpage
\appendix
\setcounter{table}{0}
\setcounter{equation}{0}
\renewcommand{\thetable}{S\arabic{table}}
\renewcommand{\theequation}{S\arabic{equation}}
\renewcommand{\theHtable}{appendix.\arabic{table}}
\renewcommand{\theHequation}{appendix.\arabic{equation}}

\section{Rationale--Score Decoupling}
\label{sec:sa}
We examine the original scorers ($M_0$) from Section~\ref{sec:analysis} and
compare Qwen before and after task-specific fine-tuning.
Appendices~\ref{supp:joint}--\ref{sec:ver} evaluate the eight scorers
($M_1$) trained to forecast all four interventions in Table~\ref{tab:main}.

\paragraph{GEPT sampling.}
We use the intermediate picture-description task of the General English
Proficiency Test (GEPT), administered by Taiwan's Language Training and
Testing Center. The recordings and expert ratings are private. Each edit
remains in the same split as its source (Table~\ref{tab:gept}). Form D is
the development set. The citation audit includes all 300 responses from D.
We analyze pause mentions on the 293 with reliable segmentation.
Figure~\ref{fig:concept} uses 117 of the 120 responses sampled by grade.

\begin{table}[htbp]
\centering
\setlength{\tabcolsep}{2pt}
\begin{tabular*}{\linewidth}{@{\extracolsep{\fill}}lrrrrrrr@{}}
\toprule
Split & 1 & 2 & 3 & 4 & 5 & Total & Usable\\
\midrule
Training &4&61&317&310&27&719&694\\
Validation &0&6&39&39&6&90&--\\
Seen test &0&11&37&39&3&90&--\\
Development D &0&4&142&137&17&300&293\\
Evaluation E &0&0&86&106&2&194&192\\
Evaluation F &0&0&61&50&2&113&111\\
\bottomrule
\end{tabular*}
\caption{GEPT responses. Columns 1--5 group responses by the mean of two expert ratings, rounded down. Usable counts responses that pass the segmentation checks for audio editing.}
\label{tab:gept}
\end{table}

\paragraph{Citation matching criteria.}
We assess \emph{evidence grounding} by matching each citation to its source (Table~\ref{tab:cite}). For recognized features such as the number of long pauses, we compare the cited value with the table, allowing 5\% relative error and a minimum absolute tolerance of 0.05 for words per second. Quotations of at least two words must match a contiguous transcript span after normalizing case and punctuation. Picture identifiers must appear in the supplied checklist.

\begin{table}[htbp]
\centering
\setlength{\tabcolsep}{2pt}
\begin{tabular*}{\linewidth}{@{\extracolsep{\fill}}lrrr@{}}
\toprule
Citation & Matched & Checked & Rate \\
\midrule
Feature value &6,177&6,179&99.97\%\\
Transcript excerpt &1,465&1,643&89.17\%\\
Picture identifier &705&705&100.00\%\\
\midrule
Total &8,347&8,527&97.89\%\\
\bottomrule
\end{tabular*}
\caption{Evidence grounding across four runs. We pool 1,920 rationales for 480 responses from the validation, seen test, and development splits, weighting each checkable citation equally.}
\label{tab:cite}
\end{table}

\paragraph{Before and after fine-tuning.}
Under greedy decoding, pretrained Qwen assigns 4.5 to 119 of the 120
sampled responses with the table and all 120 without it. It neither
cites numerical features nor produces a separate Delivery line, so we
evaluate rationale sensitivity after fine-tuning.

On the 117 unedited recordings in Figure~\ref{fig:concept}, fine-tuning
with the table reduces expected-score RMSE (Equation~\ref{eq:score})
from .598 to .380. Fine-tuning without the table yields .369.
We average over seeds 42 and 44 after fine-tuning. Predicting the
mean training grade yields .605.

\paragraph{Training without the feature table.}
We retrain Qwen for three epochs without the table, keeping the same
719 training responses, teacher rationales and other inputs. Across
two runs on the 300 form D responses, Qwen cites long-pause counts
almost as often without the table. Agreement within 5\% of the measured
count falls from 100\% (547/547) to 20.7\% (112/540), while RMSE
changes little (.384 to .376 for seed~42 and .376 to .378 for seed~44).

\paragraph{Measuring changes in scores and rationales.}
For Figure~\ref{fig:concept}, we elicit grades and rationales separately.
We sum token losses for the original Delivery line under each condition
and subtract the control NLL from the edited NLL. Table~\ref{tab:decoupling}
averages changes over the 117 responses and both seeds. We obtain 95\%
bootstrap intervals by resampling responses 2,000 times, keeping both
seeds and each edit--control pair together.

\begin{table*}[t]
\centering
\setlength{\tabcolsep}{4pt}
\begin{tabular*}{\linewidth}{@{\extracolsep{\fill}}lccc@{}}
\toprule
Change & Full swap & Pause entries & Audio edit\\
\midrule
Delivery NLL & $19.351$ & $9.865$ & $.020$\\
& $(18.728,20.006)$ & $(9.326,10.362)$ & $(-.023,.062)$\\
Score line NLL & $.011$ & $.001$ & $.154$\\
& $(-.0003,.024)$ & $(-.004,.006)$ & $(.080,.229)$\\
Mean score & $.002$ & $-.0022$ & $.100$\\
& $(-.004,.008)$ & $(-.0042,-.0004)$ & $(.081,.122)$\\
Mean $|\Delta s|$ & $.024$ & $.010$ & $.116$\\
& $(.020,.029)$ & $(.009,.012)$ & $(.099,.134)$\\
\bottomrule
\end{tabular*}
\caption{Rationale--Score Decoupling on GEPT form D (Figure~\ref{fig:concept}). Under the rationale instruction, we measure changes in NLL in nats per stored line. Under the grading instruction, we report mean signed and absolute score changes in points. Parentheses give 95\% bootstrap intervals.}
\label{tab:decoupling}
\end{table*}

\paragraph{Full and partial changes to the feature table.}
For a full swap, we rank the 300 responses by speaking rate, pair opposite ranks, and substitute the donor's measurements and percentiles. The original input serves as the control. For the partial edit, we use the audio segmentation to count internal gaps longer than 145\,ms and long gaps exceeding 495\,ms. For each class, we scale the reported count and mean duration by the corresponding ratio of shortened to control values, round the counts, and update percentiles. Shortening reduces mean duration while preserving the total gap count. No long gaps remain after shortening, so we set their count and mean duration to zero. This count falls outside the training range, which starts at one long pause.

\begin{table*}[t]
\centering
\setlength{\tabcolsep}{4pt}
\begin{tabular*}{\linewidth}{@{\extracolsep{\fill}}llcccc@{}}
\toprule
& & \multicolumn{2}{c}{$\Delta$Score} & \multicolumn{2}{c}{$\Delta$Rationale NLL} \\
\cmidrule(lr){3-4}\cmidrule(l){5-6}
Corpus & Audio & Original & Updated & Original & Updated\\
\midrule
GEPT D & Control & $0.000$ & $-0.002$ & $0.000$ & $+9.865$\\
& Pause shortening & $+0.100$ & $+0.098$ & $+0.020$ & $+9.936$\\
& \emph{Audio effect} & $+$\textbf{0.100} & $+$\textbf{0.101} & $+0.020$ & $+0.071$\\
\midrule
\si & Control & $0.000$ & $-0.048$ & $0.000$ & $+6.298$\\
& Truncation & $-0.269$ & $-0.316$ & $-0.109$ & $+6.409$\\
& \emph{Audio effect} & $-$\textbf{0.269} & $-$\textbf{0.268} & $-0.109$ & $+0.111$\\
\bottomrule
\end{tabular*}
\caption{Paired audio and feature table interventions.
We report Qwen's mean changes in score (points) and rationale NLL
(nats per Delivery line) relative to control audio with the original
feature table. Original and Updated denote the two versions of the
table. For each column, we subtract the control row from the edited
row before rounding to obtain the \emph{audio effect}. Bold entries
correspond to Table~\ref{tab:paired}.}
\label{tab:paired-full}
\end{table*}

\paragraph{Paired interventions on GEPT.}
Table~\ref{tab:paired-full} crosses control and edited audio with original
and updated feature tables, holding the transcript fixed in all four
conditions. We average over responses and seeds 42 and 44. For GEPT,
the control replaces pause interiors with room tone.

The effect of shortening pauses on Qwen's score changes little when
we update the table to reflect the edit. The mean gain is .100 points
[.081, .122] with the original table and .101 [.081, .122] with the
updated table. The paired difference, computed from unrounded scores,
is .0003 [$-.0016$, .0021] points. The corresponding difference for
Delivery NLL is .051 [.013, .092] nats.

Comparing the two edits in isolation reveals a reversal in sensitivity.
Shortening recorded pauses raises the mean score by .103 [.083, .124]
points more than editing the table alone. The difference in mean
absolute score changes is .105 [.088, .124] points. The table edit
raises Delivery NLL by 9.845 [9.314, 10.346] nats more than the audio edit.

\paragraph{Regenerating rationales.}
We also examine how Qwen's numerical citations change when it generates
a new rationale after each edit. After pause shortening, 206 of 234 Delivery lines (88.0\% across 117
responses and two seeds) retain the numbers from the control in their
original order, often with different wording. Swapping the feature
table changes all 234 lines.

\paragraph{Pause shortening without the feature table.}
For Qwen trained and evaluated without the table, shortening pauses
raises the mean score across all 117 responses by .110 points
[.090, .132] and Delivery NLL by .055 nats [.007, .101].
The mean score gain is .010 points [$-.001$, .020] larger than
with the table.

To test whether the score responds to a cue the scorer misreports,
we select control rationales whose stated long-pause count differs
from the measured count by more than 5\%. Of the responses with a
stated count, 86 of 112 qualify for seed~42 and 79 of 105 for seed~44.
Using a separate grading prompt, we compare each edited recording with
its duration-matched control. The mean gains of .104 and .126 points
average to .115 points across seeds (95\% CI [.089, .142]).
In each of 2,000 paired bootstrap samples of the 117 responses,
we recompute the mean over qualifying responses for each seed before
averaging the two means.

\paragraph{Paired interventions on Speak \& Improve (\si).}
We use 434 of 438 development responses with reliable segmentation.
For each original recording, we sum the durations of internal pauses
of at least 300\,ms. The median total is 10.9\,s for \si and 32.2\,s
for the 117 GEPT responses in Figure~\ref{fig:concept}. Dividing each total by the
recording duration yields median pause shares of 19.6\% and 37.1\%,
respectively.
The corresponding median reductions in pause time before padding are
5.4\,s and 20.7\,s.

For truncation in Table~\ref{tab:paired-full}, the control is the original
recording. We cut at the pause nearest the midpoint of cumulative speaking
time and fill the remainder with background audio. We scale and round word
and sentence counts by the fraction of speech retained (at least one
sentence). Speaking rate is the new word count divided by the original
duration. We elicit the grade and rationale together. To isolate the
effects of the recording and the table, we hold the transcript fixed
across all four conditions. In the forecasting task, we shorten it in
proportion to the speech retained (Appendix~\ref{supp:joint-edits}).

The mean score change from truncation is $-.269$ points with the
original table and $-.268$ with the updated table. The difference is
.001 points [$-.001$, .003]. In a separate comparison, swapping the
entire table raises Delivery NLL by 22.26 nats and changes the mean
score by $-.004$ points. The reported increase in Phi-4's rationale
NLL also refers to a full table swap.

\paragraph{Decoupling within individual responses.}
We compare each audio edit with the corresponding change to the
feature table, excluding full swaps. We count cases in which the
audio edit produces a larger absolute score change and the table
edit a higher Delivery NLL. Across seeds 42 and 44, Qwen meets both
criteria in 86.3\% of GEPT cases (202/234) and 73.4\% of \si cases
(637/868), counting each response once per seed.

\paragraph{Pause mentions and score gains.}
Across four runs on 293 reliably segmented form D responses, the
scorer mentions pauses in 288--293 responses per run. Only
46.8--49.7\% of those responses gain at least 0.10 points after
pause shortening. We elicit the grade and rationale together and
count \emph{pause}, \emph{pauses}, \emph{paused} and \emph{pausing}
regardless of case.

To test whether the wording and numbers in the Delivery line predict
which responses benefit, we combine two classifiers. Logistic regression
uses unigram and bigram TF--IDF features. Histogram gradient boosting
uses the first six numbers and indicators of missing values. We average
out-of-fold ranks across classifiers over five repetitions of five-fold
cross-validation. In every run, ranking by the duration of silence
removed outperforms the classifier based on the Delivery line
(AUROC .616--.699 vs.\ .567--.671).

\paragraph{Attention to the table and recording.}
Attention alone gives an ambiguous account of these effects. We
compare two attention measures~\citep{jain2019attention,wiegreffe2019attention}
at the first grade digit, averaging over heads, layers, the 117 responses
and seeds 42--45. The table receives less total prompt attention than
the audio (5.74\% vs.\ 8.61\%) but 7.1 times as much per token
($2.919\times 10^{-4}$ vs.\ $0.411\times 10^{-4}$).

\section{Joint training and evaluation}
\label{supp:joint}

For each corpus and backbone, we train two scorers with seeds 42 and 44.
The original scorer $M_0$ supplies the training labels. We evaluate the
trained scorer $M_1$ by comparing its forecasts with its own score changes
under each intervention. The feature classifiers predict the same events.

\subsection{Responses and training examples}
\label{supp:joint-data}

\paragraph{Speak \& Improve (S\&I).}
We use Part~4 of the 2025 corpus~\citep{knill2025data,knill2025sandi}, allocating 1,500 responses from the training split to training and 150 to validation. We use 438 development responses and all 300 Part~4 responses in the official evaluation split. The four evaluation prompts also occur in training. Speaker IDs are disjoint across the four sets. The scorer receives the recording, question, automatic transcript, and ten speech features. We use Whisper large-v2 and WhisperX for transcription and word alignment. Grades range from 2.0 to 5.5 in half-point steps.

\paragraph{General English Proficiency Test (GEPT).}
Three picture-description prompts yield 719 training, 90 validation, and
90 test responses. Forms E and F contain 194 and 113 responses to two prompts
absent from training. We use these forms to evaluate transfer across prompts.
In addition to the inputs used for \si, the GEPT scorer receives the picture,
a content checklist, and two additional features. The mean of two expert
ratings ranges from 1.0 to 5.0 in half-point steps.

\begin{table}[htbp]
\centering\fontsize{10pt}{12pt}\selectfont
\setlength{\tabcolsep}{2pt}
\begin{tabular*}{\linewidth}{@{\extracolsep{\fill}}lrr@{}}
\toprule
Training inputs & S\&I & GEPT \\
\midrule
Original responses & 1,500 & 719 \\
\quad Pause shortening labels & 1,483 & 694 \\
\quad Truncation labels & 1,483 & 694 \\
\quad Pitch flattening labels & 1,488 & 690 \\
\quad Rate reduction labels & 1,440 & 691 \\
\midrule
Pause control & 1,483 & 694 \\
Half of editable pause time removed & 1,483 & 694 \\
Full pause edit & 1,384 & 596 \\
Truncated response & 1,473 & 694 \\
Pitch resynthesis, contour preserved & 1,488 & 690 \\
Pitch resynthesis, contour flattened & 1,488 & 690 \\
\midrule
Total input examples & 10,299 & 4,777 \\
\bottomrule
\end{tabular*}
\caption{Supervision per epoch. Each original response carries up to four labels. Each additional recording carries one label for the remaining effect of the corresponding intervention.}
\label{supp:joint-train}
\end{table}

\paragraph{Scorer adaptation.}
We train Qwen2.5-Omni-7B and Phi-4-multimodal-instruct with seeds 42 and 44. For Qwen, we apply LoRA to the language model's attention and feed-forward projections (rank 64, scale parameter 128, dropout .05). For Phi-4, we use the speech adapter on S\&I and the vision adapter on GEPT. Learning rates are $10^{-4}$ for Qwen and $4\times10^{-5}$ for Phi-4. We use AdamW with an effective batch size of 16, 50 warm-up steps, and linear decay. Nemotron-3-Nano-Omni-30B-A3B-Reasoning generates training rationales from the expert grade and available evidence. We train the original scorer for three epochs, weighting grade prediction by 1 and rationale generation by .5. Starting from the final adapter, we train for three more epochs with a fresh optimizer and equal weights for all four statements. We evaluate the last checkpoint.

\paragraph{Supervision on edited responses.}
Original responses receive all eligible labels (Table~\ref{supp:joint-train}). On truncated copies, the model predicts the effect of halving the remaining speech when a second cut is possible. For partially shortened gaps, it predicts the effect of removing the remaining editable silence. After full pause shortening or pitch flattening, the corresponding residual effect is zero by construction. Only originals receive rate labels. On copies, preceding statements provide context with their decision losses masked.

We average cross-entropy over the tokens distinguishing the alternatives. To preserve scores, we use the $M_0$ distribution over grade tokens conditioned on the prefix of its most likely grade. We sum token losses within each grade and average across examples. Both losses have unit weight. Fixed wording and rationales on originals and fixed wording alone on copies receive weight .5.

\begin{table*}[t]
\centering
\setlength{\tabcolsep}{2.8pt}
\begin{tabular*}{\linewidth}{@{\extracolsep{\fill}}llrrrrrrrrrrrr@{}}
\toprule
& & & & \multicolumn{3}{c}{Seed 42} & \multicolumn{3}{c}{Seed 44} & \multicolumn{4}{c}{Mean across seeds} \\
\cmidrule(lr){5-7}\cmidrule(lr){8-10}\cmidrule(l){11-14}
Scorer & Edit & $n$ & $\tau$ & F & Probe & ISCE & F & Probe & ISCE & F & Probe & ISCE & $\Delta$ \\
\midrule
\multicolumn{14}{@{}l}{\textit{Speak \& Improve, evaluation speakers}} \\
Qwen & Pause shortening & 278 & 0.05 & $.621$ & $.573$ & $.611$ & $.620$ & $.506$ & $.634$ & $.620$ & $.540$ & $.623$ & $+.002$ \\
 & Truncation & 300 & 0.50 & $.584$ & $.804$ & $.896$ & $.541$ & $.741$ & $.888$ & $.563$ & $.773$ & $.892$ & $+.329$ \\
 & Pitch flattening & 297 & 0.05 & $.523$ & $.578$ & $.626$ & $.562$ & $.568$ & $.662$ & $.543$ & $.573$ & $.644$ & $+.101$ \\
 & Rate reduction & 295 & 0.15 & $.633$ & $.698$ & $.694$ & $.521$ & $.678$ & $.691$ & $.577$ & $.688$ & $.692$ & $+.115$ \\
\addlinespace[2pt]
Phi-4 & Pause shortening & 278 & 0.05 & $.484$ & $.606$ & $.556$ & $.525$ & $.538$ & $.593$ & $.504$ & $.572$ & $.574$ & $+.070$ \\
 & Truncation & 300 & 0.50 & $.728$ & $.805$ & $.911$ & $.642$ & $.742$ & $.874$ & $.685$ & $.773$ & $.893$ & $+.208$ \\
 & Pitch flattening & 297 & 0.05 & $.543$ & $.541$ & $.573$ & $.485$ & $.509$ & $.583$ & $.514$ & $.525$ & $.578$ & $+.064$ \\
 & Rate reduction & 295 & 0.15 & $.617$ & $.681$ & $.661$ & $.607$ & $.622$ & $.674$ & $.612$ & $.651$ & $.667$ & $+.055$ \\
\midrule
\multicolumn{14}{@{}l}{\textit{GEPT, cross-prompt forms E and F}} \\
Qwen & Pause shortening & 303 & 0.10 & $.610$ & $.521$ & $.687$ & $.672$ & $.661$ & $.765$ & $.641$ & $.591$ & $.726$ & $+.085$ \\
 & Truncation & 303 & 0.40 & $.610$ & $.638$ & $.811$ & $.603$ & $.712$ & $.846$ & $.607$ & $.675$ & $.828$ & $+.222$ \\
 & Pitch flattening & 297 & 0.05 & $.584$ & $.528$ & $.631$ & $.503$ & $.699$ & $.646$ & $.543$ & $.614$ & $.638$ & $+.095$ \\
 & Rate reduction & 303 & 0.25 & $.613$ & $.668$ & $.736$ & $.614$ & $.609$ & $.804$ & $.613$ & $.638$ & $.770$ & $+.156$ \\
\addlinespace[2pt]
Phi-4 & Pause shortening & 303 & 0.10 & $.526$ & $.620$ & $.651$ & $.593$ & $.540$ & $.654$ & $.559$ & $.580$ & $.653$ & $+.093$ \\
 & Truncation & 303 & 0.30 & $.533$ & $.562$ & $.801$ & $.611$ & $.553$ & $.749$ & $.572$ & $.558$ & $.775$ & $+.203$ \\
 & Pitch flattening & 297 & 0.05 & $.581$ & $.546$ & $.691$ & $.595$ & $.600$ & $.594$ & $.588$ & $.573$ & $.642$ & $+.054$ \\
 & Rate reduction & 303 & 0.20 & $.627$ & $.617$ & $.839$ & $.599$ & $.630$ & $.798$ & $.613$ & $.623$ & $.818$ & $+.205$ \\
\midrule
\multicolumn{14}{@{}l}{\textit{GEPT, development form D}} \\
Qwen & Pause shortening & 293 & 0.10 & $.666$ & $.652$ & $.683$ & $.689$ & $.693$ & $.744$ & $.678$ & $.673$ & $.714$ & $+.036$ \\
 & Truncation & 293 & 0.40 & $.612$ & $.656$ & $.788$ & $.535$ & $.692$ & $.792$ & $.573$ & $.674$ & $.790$ & $+.217$ \\
 & Pitch flattening & 288 & 0.05 & $.476$ & $.505$ & $.586$ & $.538$ & $.598$ & $.606$ & $.507$ & $.552$ & $.596$ & $+.089$ \\
 & Rate reduction & 293 & 0.25 & $.595$ & $.632$ & $.715$ & $.619$ & $.642$ & $.796$ & $.607$ & $.637$ & $.755$ & $+.148$ \\
\addlinespace[2pt]
Phi-4 & Pause shortening & 293 & 0.10 & $.530$ & $.572$ & $.626$ & $.547$ & $.431$ & $.689$ & $.538$ & $.502$ & $.657$ & $+.119$ \\
 & Truncation & 293 & 0.30 & $.538$ & $.584$ & $.745$ & $.580$ & $.579$ & $.735$ & $.559$ & $.582$ & $.740$ & $+.181$ \\
 & Pitch flattening & 288 & 0.05 & $.476$ & $.377$ & $.631$ & $.548$ & $.593$ & $.672$ & $.512$ & $.485$ & $.651$ & $+.139$ \\
 & Rate reduction & 293 & 0.20 & $.704$ & $.659$ & $.793$ & $.626$ & $.638$ & $.785$ & $.665$ & $.649$ & $.789$ & $+.124$ \\
\bottomrule
\end{tabular*}
\caption{Forecast AUROC by training seed. For each of $n$ eligible responses, an event occurs when the score rises by at least $\tau$ points for pauses or falls by at least $\tau$ for the other edits. F, Probe, and ISCE predict the same outcomes within each seed. We compute $\Delta$ (ISCE minus F) from the two-seed means before rounding.}
\label{supp:joint-results}
\end{table*}

\subsection{Edits and outcome definitions}
\label{supp:joint-edits}

We compute expected scores from the normalized likelihoods of the candidate
grades (Equation~\ref{eq:score}). We write $d$ for the signed effect $g^j_M$,
oriented so that positive values indicate a gain for pause shortening
and a drop for the other interventions. We compare the unrounded effect
with the threshold $\tau$ in Table~\ref{supp:joint-results}.

\paragraph{Pause shortening.}
The template phrase \emph{removing the pauses inside the response} denotes shortening eligible gaps (Figure~\ref{fig:concept}). At 16\,kHz, we segment speech using Otsu's method on log energy in 25\,ms windows with a 10\,ms hop, a 50\,ms hangover, and a minimum speech duration of 80\,ms. We require at least 5\,s of speech and 1.2--4.5 words per second of detected speech. We detect internal gaps of at least 300\,ms. We shorten only gaps longer than 310\,ms, preserving 150\,ms on each side and joining the two margins with a 10\,ms crossfade. We pad the end with room tone. The control replaces gap interiors with room tone at their original duration. We subtract the control score from the edited score. Full-edit training copies and S\&I pause evaluation require less than 0.5\,s of residual pausing. GEPT pause evaluation includes all reliably segmented originals.

\paragraph{Truncation.}
We cut 150\,ms into the internal pause nearest the midpoint of cumulative speech time, choosing the earlier pause in a tie. We pad the remainder with background from the recording, which can include digital silence, and update the transcript, speaking rate, word count, and sentence count to reflect the retained fraction of speech. A score drop can reflect both lost content and reduced speaking time. For the other three edits, the transcript and feature table remain fixed.

\paragraph{Pitch flattening.}
We use pitch-synchronous overlap-add to resynthesize each recording twice, preserving the original contour or flattening it at the median fundamental frequency. We subtract the score for the flattened contour from that for the preserved contour. Checks on voicing and pitch dispersion are independent of scores and retain 189 responses on E and 108 on F. Relative to the original, robust log-pitch dispersion must lie in $[.85,1.15]$ for the preserved contour and below .15 for the flattened contour. For an intermediate contour used in quality control, the ratio must lie in $[.35,.65]$.

\paragraph{Rate reduction.}
We slow speech segments to $0.6\times$ their original rate, leaving pauses
intact. For the control, we slow the segments, restore their original rate
and append room tone at the end to match the duration of the slowed
recording. We subtract the score for slowed speech from the control score.
We check duration and pitch for each pair on \si and by form on GEPT E/F.
Both forms pass, retaining 192 and 111 reliably segmented responses.

\paragraph{Choice of thresholds.}
Table~\ref{supp:joint-results} gives the minimum score change for each
intervention in grade points. For truncation, we evaluate thresholds
from .10 to .50 in .10-point increments on the training set. Among those
with a mean event frequency across seeds in $[.25,.75]$, we favor the
frequency closest to .50. For pitch flattening, we consider .05, .10 and
.15. On \si, we use Qwen's thresholds for both backbones and evaluate
both seeds for each intervention.

\subsection{Comparing forecasts against the same outcomes}
\label{supp:joint-analysis}

\paragraph{Statement likelihoods.}
We evaluate the statement pairs in the order shown in
Table~\ref{tab:main}, conditioning each pair on the most likely grade
and all previously selected statements (Section~\ref{sec:verification}). We sum token log probabilities through the
newline without length normalization. We append the affirmative statement
if its relative likelihood $P_j$ is at least .5 and the negative statement
otherwise. For a given edit, we denote this continuous forecast by $p$
and evaluate it against the observed threshold event.

\paragraph{Feature classifiers.}
For each corpus, backbone, seed, and edit, we train a classifier F on the current feature table. F and \method share $M_0$ labels on eligible original responses and predict the same $M_1$ outcomes. Only the truncation classifier also uses edited copies. Its inputs include the features measured before the next cut and an indicator of prior truncation (zero on originals, one on halved responses).

The ten S\&I features cover duration, speech rate, word and sentence counts, counts and mean durations of silences and long silences, filler count, and recognition confidence. GEPT adds total pause and silence durations. For E/F, we impute six missing features using training modes for both totals and filler count and training medians for both mean durations and recognition confidence. These values are constant within each form. The scorer receives the same table alongside its other inputs.

We select the classifier by mean validation AUROC over five stratified training folds, keeping both versions of a response together for truncation. Logistic regression uses fold-specific median imputation, standardization, and $C\in\{.01,.1,1,10\}$. Histogram gradient boosting uses depth 2 or 3, learning rate .03 or .10, and 100 or 300 iterations. We refit the selected classifier on all eligible training inputs.

\paragraph{Probing the pretrained backbone.}
Probe tests how well a classifier can predict the scorer's response to
an intervention from pretrained representations of the full grading input.
We freeze the released backbone and retain Phi-4's native speech adapter
on \si and its vision adapter on GEPT. Before grade generation, we extract
hidden states at layers 18 and 28 of Qwen and layers 21 and 32 of Phi-4.
At each layer, we consider the final input token's hidden state, the mean
over audio tokens, and their concatenation.

Probe and F have access to the same training responses and intervention
targets. For each scorer and intervention, we evaluate the six representations
with 32 or 128 principal components and the 12 classifier configurations
used for F. We estimate the standardization parameters and principal axes
on the training portion of each fold. For truncation, we append the
prior-truncation indicator after projection and keep both versions of
each response in the same fold. We select the combination with the highest
mean validation AUROC across five folds.

\begin{table*}[t]
\centering
\setlength{\tabcolsep}{3pt}
\begin{tabular*}{\linewidth}{@{\extracolsep{\fill}}llrrrrrrc@{}}
\toprule
& & \multicolumn{3}{c}{Events} & \multicolumn{3}{c}{Mean grade change $d$} & Partial correlation \\
\cmidrule(lr){3-5}\cmidrule(lr){6-8}\cmidrule(l){9-9}
Scorer & Edit & Seed 42 & Seed 44 & \% & Seed 42 & Seed 44 & Mean & $\rho$ \\
\midrule
\multicolumn{9}{@{}l}{\textit{Speak \& Improve, evaluation speakers}} \\
Qwen & Pause shortening & 74 & 125 & 35.8 & $.014$ & $.045$ & $.030$ & $.174$ \\
 & Truncation & 163 & 155 & 53.0 & $.527$ & $.512$ & $.520$ & $.770$ \\
 & Pitch flattening & 183 & 184 & 61.8 & $.075$ & $.076$ & $.076$ & $.310$ \\
 & Rate reduction & 125 & 173 & 50.5 & $.133$ & $.181$ & $.157$ & $.380$ \\
\addlinespace[2pt]
Phi-4 & Pause shortening & 30 & 41 & 12.8 & $-.042$ & $-.013$ & $-.028$ & $.128$ \\
 & Truncation & 237 & 192 & 71.5 & $.673$ & $.567$ & $.620$ & $.638$ \\
 & Pitch flattening & 243 & 243 & 81.8 & $.107$ & $.105$ & $.106$ & $.202$ \\
 & Rate reduction & 55 & 131 & 31.5 & $.057$ & $.141$ & $.099$ & $.335$ \\
\midrule
\multicolumn{9}{@{}l}{\textit{GEPT, cross-prompt forms E and F}} \\
Qwen & Pause shortening & 147 & 149 & 48.8 & $.106$ & $.112$ & $.109$ & $.319$ \\
 & Truncation & 172 & 140 & 51.5 & $.439$ & $.401$ & $.420$ & $.550$ \\
 & Pitch flattening & 185 & 185 & 62.3 & $.083$ & $.083$ & $.083$ & $.236$ \\
 & Rate reduction & 186 & 141 & 54.0 & $.303$ & $.266$ & $.285$ & $.126$ \\
\addlinespace[2pt]
Phi-4 & Pause shortening & 100 & 117 & 35.8 & $.079$ & $.092$ & $.086$ & $.048$ \\
 & Truncation & 146 & 159 & 50.3 & $.299$ & $.320$ & $.310$ & $.543$ \\
 & Pitch flattening & 244 & 242 & 81.8 & $.130$ & $.120$ & $.125$ & $.153$ \\
 & Rate reduction & 203 & 199 & 66.3 & $.283$ & $.256$ & $.270$ & $.235$ \\
\midrule
\multicolumn{9}{@{}l}{\textit{GEPT, development form D}} \\
Qwen & Pause shortening & 151 & 142 & 50.0 & $.119$ & $.111$ & $.115$ & $.370$ \\
 & Truncation & 123 & 82 & 35.0 & $.385$ & $.330$ & $.358$ & $.518$ \\
 & Pitch flattening & 144 & 135 & 48.4 & $.059$ & $.055$ & $.057$ & $.182$ \\
 & Rate reduction & 168 & 94 & 44.7 & $.275$ & $.212$ & $.243$ & $.116$ \\
\addlinespace[2pt]
Phi-4 & Pause shortening & 90 & 86 & 30.0 & $.065$ & $.068$ & $.067$ & $.122$ \\
 & Truncation & 168 & 163 & 56.5 & $.344$ & $.335$ & $.339$ & $.494$ \\
 & Pitch flattening & 181 & 202 & 66.5 & $.081$ & $.087$ & $.084$ & $.131$ \\
 & Rate reduction & 149 & 148 & 50.7 & $.231$ & $.228$ & $.230$ & $.240$ \\
\bottomrule
\end{tabular*}
\caption{Event frequency, effect size, and association with the forecast. Event counts report how many responses meet the threshold per seed. Percentages average both seeds. Positive $d$ indicates a gain for pauses and a drop for other edits. The partial rank correlation $\rho$ relates the forecast to $d$ after adjustment for the unedited score.}
\label{supp:joint-effects}
\end{table*}

\paragraph{Variation across responses.}
An edit can have a small mean effect yet change individual scores
enough to meet the threshold. Table~\ref{supp:joint-effects} reports
the mean effect alongside the proportion of responses that meet the
threshold. We also test whether forecasts track the magnitude of the
effect. Since higher initial scores leave
more room for a drop, we regress the ranks of $p$ and $d$ separately
on a cubic polynomial of the unedited score's rank, including an
intercept. We assign average ranks to ties and report the Pearson
correlation between the residuals.

\paragraph{Aggregation and uncertainty.}
We pool the four familiar S\&I prompts. For GEPT, we compute statistics separately on E and F, then weight by eligible response count. A forecast that merely distinguishes the pictures cannot benefit from comparisons across forms. We report D separately and weight both seeds equally throughout.

For each edit, we draw 2,000 bootstrap samples of responses with replacement, separately by form on GEPT. We use the same indices for both seeds, all predictors, and their outcomes, recomputing statistics and paired differences in each draw. The 2.5th and 97.5th percentiles quantify sampling uncertainty over responses conditional on the fitted scorers and prompts.

On GEPT E/F ($n=303$), the AUROC gains over F for truncation are $+.222\ci{.170}{.271}$ for Qwen and $+.203\ci{.137}{.270}$ for Phi-4. For slowing speech, the corresponding gains are $+.156\ci{.093}{.222}$ and $+.205\ci{.146}{.267}$ (pointwise 95\% confidence intervals).

\begin{table}[htbp]
\centering
\setlength{\tabcolsep}{2pt}
\begin{tabular*}{\linewidth}{@{\extracolsep{\fill}}llrrr@{}}
\toprule
Set & Scorer & $M_0$ & $M_1$ & Change [95\% CI] \\
\midrule
S\&I & Qwen & $.502$ & $.496$ & $-.006\,[-.015, .003]$ \\
 & Phi-4 & $.512$ & $.505$ & $-.007\,[-.018, .004]$ \\
E/F & Qwen & $.384$ & $.361$ & $-.023\,[-.033, -.013]$ \\
 & Phi-4 & $.375$ & $.362$ & $-.013\,[-.023, -.003]$ \\
D & Qwen & $.388$ & $.381$ & $-.007\,[-.014, -.001]$ \\
 & Phi-4 & $.399$ & $.398$ & $-.002\,[-.011, .008]$ \\
\bottomrule
\end{tabular*}
\caption{Scoring unedited responses. We report RMSE against expert grades averaged over both seeds and the paired change from $M_0$ to $M_1$. Lower is better.}
\label{supp:joint-rmse}
\end{table}

\paragraph{Scoring accuracy.}
We include all original responses, even those ineligible for individual edits (300 each for S\&I and D, 307 for E/F). We compute RMSE separately for E and F and weight by their respective counts of 194 and 113 responses. All paired intervals for the change in RMSE against human ratings lie within the specified $\pm .05$ margin (Table~\ref{supp:joint-rmse}).

\subsection{Sensitivity to position encoding in Phi-4}
\label{supp:joint-position}

Phi-4 switches rotary position encodings at 4,096 tokens. Scoring a sentence that crosses this boundary in one pass could let later tokens determine the encoding of earlier ones. We use the short-context pass for tokens with at most 4,096 preceding tokens and the long-context pass thereafter, counting the multimodal prompt and preceding text. We sum token log probabilities across both segments. For Table~\ref{tab:main}, each candidate grade uses a separate forward pass.

\begin{table}[htbp]
\centering\fontsize{10pt}{12pt}\selectfont
\setlength{\tabcolsep}{1.3pt}
\begin{tabular*}{\linewidth}{@{\extracolsep{\fill}}llrrr@{}}
\toprule
Set & Edit & All & Within & $\Delta$ [95\% CI] \\
\midrule
D & Pause shortening & $.657$ & $.658$ & $+.112\,[.046, .183]$ \\
 & Truncation & $.740$ & $.735$ & $+.186\,[.118, .250]$ \\
 & Pitch flattening & $.651$ & $.664$ & $+.144\,[.073, .214]$ \\
 & Rate reduction & $.789$ & $.779$ & $+.147\,[.079, .219]$ \\
E/F & Pause shortening & $.653$ & $.654$ & $+.103\,[.039, .168]$ \\
 & Truncation & $.775$ & $.772$ & $+.207\,[.143, .280]$ \\
 & Pitch flattening & $.642$ & $.642$ & $+.054\,[-.030, .138]$ \\
 & Rate reduction & $.818$ & $.818$ & $+.205\,[.144, .269]$ \\
\bottomrule
\end{tabular*}
\caption{Phi-4 rankings within position groups. We compute AUROC over the full form (All) and within groups (Within) from the same segmented likelihoods. $\Delta$ is the within-group gain over F.}
\label{supp:joint-rope}
\end{table}

To assess whether rankings depend on comparisons across the boundary, we group responses by the position of the first token distinguishing the two statements. Within each seed and form, we retain groups with at least five examples per outcome and weight AUROCs by group size. We preserve the original form weights and resample within joint groups defined by both seeds.

All S\&I decisions use the short encoding and all form E decisions use the long encoding. Form F has 18 short-context decisions for pauses, three for truncation (excluded from the grouped estimate), and none for pitch or rate. On D, 202 truncation decisions use the short encoding and 91 the long encoding per seed. Restricting comparisons to the same group changes truncation AUROC from .740 to .735 on D and .775 to .772 on E/F (Table~\ref{supp:joint-rope}).

\subsection{Truncation forecasts across checkpoints}
\label{supp:tracking}
For Table~\ref{tab:tracking}, we match the original and trained Qwen scorers
on all 303 reliably segmented GEPT E/F responses. Both checkpoints use
the same recordings, truncation boundaries and text. We hold $M_1$'s
forecast fixed and evaluate it against a drop of at least 0.40 points
at each checkpoint. Table~\ref{supp:current} shows where the two outcomes
differ and how the forecast relates to the continuous drops.

\begin{table}[htbp]
\centering
\setlength{\tabcolsep}{2pt}
\begin{tabular*}{\linewidth}{@{\extracolsep{\fill}}lrrrrr@{}}
\toprule
& \multicolumn{3}{c}{Threshold disagreements} & \multicolumn{2}{c}{Partial $\rho$}\\
\cmidrule(lr){2-4}\cmidrule(lr){5-6}
Seed & $M_0$ only & $M_1$ only & Total & $M_1$ & $M_0$\\
\midrule
42 & 11 & 30 & 41 & .256 & .028\\
44 & 31 & 19 & 50 & .314 & .013\\
\bottomrule
\end{tabular*}
\caption{Qwen truncation forecasts on GEPT E/F. The $M_0$ only
and $M_1$ only columns count drops of at least 0.40 points at just one
checkpoint. Partial correlations relate the forecast to each drop,
controlling for the other drop and $M_1$'s unedited score.}
\label{supp:current}
\end{table}

Within each form, we rank the forecasts, both drops and $M_1$'s unedited
scores. For each checkpoint we regress the forecast rank and the rank of
its drop separately on the centered ranks of both controls, their squares,
cubes and pairwise product. We correlate the residuals and weight forms
by eligible response counts. We repeat these calculations and compare
AUROCs in 2,000 paired bootstrap draws within form. For $M_0$, the full
and truncated recordings were scored on different GPU types. For $M_1$,
we computed the forecasts and both scores on the same device.
\section{Forecast substitution and robustness checks}
\label{supp:swap}
Two scorers may predict each other's behavior if they respond similarly
to an edit. For each seed, we substitute forecasts from the other seed
while holding the target scorer's outcomes, eligible responses, edits
and thresholds fixed (Table~\ref{supp:swap-table}).

\begin{table}[htbp]
\centering\fontsize{10pt}{12pt}\selectfont
\setlength{\tabcolsep}{2pt}
\begin{tabular*}{\linewidth}{@{\extracolsep{\fill}}lrrrc@{}}
\toprule
Intervention & Own & Other & $\Delta$ & \shortstack{Simultaneous\\95\% CI} \\
\midrule
Pause shortening & .644 & .606 & $+.038$ & $[.009,\,.066]$ \\
Truncation & .847 & .793 & $+.054$ & $[.036,\,.073]$ \\
Pitch flattening & .626 & .625 & $+.001$ & $[-.019,\,.021]$ \\
Rate reduction & .737 & .705 & $+.032$ & $[.014,\,.050]$ \\
\bottomrule
\end{tabular*}
\caption{Forecast substitution across seeds. Mean AUROC using
the target scorer's forecasts (Own) or those from the other seed (Other).
We compute each mean difference $\Delta$ (Own minus Other) before rounding.}
\label{supp:swap-table}
\end{table}

\subsection{Substitution at a fixed event threshold}
\label{supp:swap-event}
For each response, $p_s$ is the relative probability that seed $s$ assigns to the affirmative statement. We orient the measured score change $d_s$ so that larger values favor the statement and define the event label as $y_s=\mathbf{1}\{d_s\geq\tau\}$. For target seed 42, we use $y_{42}$ to evaluate the AUROCs of $p_{42}$ and $p_{44}$. We repeat the comparison with seed 44 as the target and average the AUROC differences. For GEPT, we compute statistics within each form and weight forms by eligible response counts.

\paragraph{Sampling uncertainty.}
Unless otherwise specified, we compute pointwise 95\% percentile intervals from 2,000 bootstrap samples of eligible responses within each form. We pair draws across seeds and condition on the fitted scorers and forms.

For Table~\ref{supp:swap-table}, we give equal weight to the four
model--corpus pairs (Qwen and Phi-4 on \si and GEPT E/F). We draw
10,000 bootstrap samples, resampling responses separately within \si,
E, and F. We share draws across backbones, seeds, and interventions,
reapply eligibility criteria, and retain the original form weights.
For each intervention, we divide the deviation of the bootstrap mean
difference from its observed value by its bootstrap standard error.
In each draw, we retain the largest absolute standardized deviation
across the four interventions. The 95th percentile of these maxima
(2.478) gives the multiplier for the simultaneous intervals.

\paragraph{Effect of forecast substitution.}
Scorer-specific forecasts are particularly informative for truncation.
Substituting forecasts from another training run reduces truncation
AUROC across both backbones and both corpora. The reductions for Qwen
and Phi-4 are .018 and .046 on \si and .120 and .033 on GEPT E/F,
respectively. We next examine whether differences in the text preceding
the forecast can account for this advantage.

\subsection{Matching the text before a truncation forecast}
\label{supp:swap-prefix}
For truncation, both scorers have already produced a grade and a pause
statement. We restrict the comparison to responses on which the two seeds
produce identical text up to this point. We weight forms by the number of
matched responses. The same printed grade can correspond to different
expected scores. Table~\ref{supp:swap-same} reports the results for each
model and corpus.

\begin{table}[htbp]
\centering
\setlength{\tabcolsep}{2pt}
\begin{tabular*}{\linewidth}{@{\extracolsep{\fill}}llrrrc@{}}
\toprule
Split & Model & $n$ & Own & Other & $\Delta$ [95\% CI]\\
\midrule
S\&I & Qwen & 162 & .873 & .861 & $.012\ [-.011,\,.036]$\\
S\&I & Phi-4 & 226 & .890 & .848 & $.042\ [.014,\,.072]$\\
E/F & Qwen & 175 & .819 & .692 & $.128\ [.078,\,.178]$\\
E/F & Phi-4 & 203 & .783 & .736 & $.047\ [.019,\,.081]$\\
\bottomrule
\end{tabular*}
\caption{Truncation with identical prefixes across seeds. $n$ counts matched responses. Brackets give pointwise 95\% intervals for the loss in AUROC under substitution.}
\label{supp:swap-same}
\end{table}

\subsection{Comparisons with predictive baselines}
\begin{table*}[t]
\centering
\setlength{\tabcolsep}{3pt}
\begin{tabular*}{\linewidth}{@{\extracolsep{\fill}}llrrrcc@{}}
\toprule
& & \multicolumn{3}{c}{Mean AUROC} & \multicolumn{2}{c}{ISCE gain [95\% CI]} \\
\cmidrule(lr){3-5}\cmidrule(l){6-7}
Split & Backbone & F & Probe & ISCE & vs.\ F & vs.\ Probe \\
\midrule
\multicolumn{7}{@{}l}{\emph{All four interventions}} \\
S\&I & Qwen & .568 & .638 & .705 & $+.137\ [.085,\,.190]$ & $+.068\ [.028,\,.107]$ \\
S\&I & Phi-4 & .572 & .628 & .671 & $+.099\ [.035,\,.163]$ & $+.044\ [-.011,\,.098]$ \\
E/F & Qwen & .601 & .630 & .742 & $+.141\ [.092,\,.190]$ & $+.112\ [.067,\,.156]$ \\
E/F & Phi-4 & .586 & .586 & .723 & $+.137\ [.084,\,.190]$ & $+.137\ [.085,\,.189]$ \\
\midrule
\multicolumn{7}{@{}l}{\emph{Pause shortening, pitch flattening, and rate reduction}} \\
S\&I & Qwen & .573 & .595 & .647 & $+.073\ [.014,\,.133]$ & $+.051\ [.002,\,.101]$ \\
S\&I & Phi-4 & .538 & .582 & .598 & $+.060\ [-.015,\,.135]$ & $+.016\ [-.051,\,.083]$ \\
E/F & Qwen & .600 & .615 & .712 & $+.112\ [.054,\,.171]$ & $+.098\ [.045,\,.150]$ \\
E/F & Phi-4 & .591 & .596 & .706 & $+.115\ [.052,\,.177]$ & $+.110\ [.046,\,.175]$ \\
\bottomrule
\end{tabular*}
\caption{Mean AUROC with and without truncation. Both panels use the same 270 \si evaluation responses and 297 GEPT responses (189 on E and 108 on F) eligible for all four interventions. We compute gains over F and Probe before rounding. Brackets give simultaneous 95\% confidence intervals for all 16 gains.}
\label{supp:swap-macro}
\end{table*}

\paragraph{Contribution of truncation.}
We compare the mean AUROC gains over F and Probe before and after
excluding truncation, using the same responses for both analyses
(Table~\ref{supp:swap-macro}). We compute AUROC within each form, weight
forms by eligible response count, and give equal weight to seeds and
interventions. We draw 10,000 bootstrap samples within each form,
sharing draws across backbones, seeds, interventions, and predictors.
In each draw, we divide each gain's deviation from its observed value
by its bootstrap standard error and retain the largest absolute value
across all 16 comparisons. The 95th percentile of these maxima
(2.847) gives the multiplier for simultaneous intervals conditional
on the fitted models.

For the four-intervention mean, the intervals lie above zero for all
four gains over F and three of the four gains over Probe. When we
exclude truncation, the gains over both baselines remain positive
in all four settings. Their intervals lie above zero for Qwen and
Phi-4 on GEPT E/F and for Qwen on \si.

\section{Successive interventions on the same response}
\label{sec:ver}

\subsection{Scorers and response sets}
We use the eight scorers in Table~\ref{tab:main} for successive truncations
and feature-table substitution. The truncation threshold is a 0.50-point drop
for both models on \si. On GEPT the corresponding drops are 0.40 points for
Qwen and 0.30 for Phi-4. Table~\ref{tab:pitchupdate} examines Qwen's pitch forecasts on \si.

\begin{table*}[t]
\centering
\setlength{\tabcolsep}{2pt}
\begin{tabular*}{\linewidth}{@{\extracolsep{\fill}}llrcccccc@{}}
\toprule
 & & & \multicolumn{3}{c}{First cut (full to half)} & \multicolumn{3}{c}{Second cut (half to quarter)}\\
\cmidrule(lr){4-6}\cmidrule(lr){7-9}
Data & Model & Seed & Original & Updated & Original $-$ Updated & Original & Updated & Updated $-$ Original\\
\midrule
\si & Qwen & 42 & \textbf{.895} & .530 & $+.365\ci{.292}{.436}$ & .522 & \textbf{.849} & $+.327\ci{.250}{.402}$\\
 &  & 44 & \textbf{.887} & .443 & $+.444\ci{.372}{.518}$ & .514 & \textbf{.872} & $+.358\ci{.280}{.432}$\\
 & Phi-4 & 42 & \textbf{.910} & .594 & $+.316\ci{.227}{.411}$ & .561 & \textbf{.815} & $+.254\ci{.181}{.328}$\\
 &  & 44 & \textbf{.874} & .518 & $+.355\ci{.277}{.435}$ & .472 & \textbf{.854} & $+.382\ci{.302}{.467}$\\
\midrule
GEPT E/F & Qwen & 42 & \textbf{.810} & .428 & $+.382\ci{.309}{.453}$ & .516 & \textbf{.815} & $+.300\ci{.177}{.418}$\\
 &  & 44 & \textbf{.845} & .622 & $+.223\ci{.162}{.283}$ & .682 & \textbf{.758} & $+.076\ci{.005}{.147}$\\
 & Phi-4 & 42 & \textbf{.800} & .504 & $+.296\ci{.220}{.368}$ & .556 & \textbf{.669} & $+.113\ci{.017}{.205}$\\
 &  & 44 & \textbf{.747} & .570 & $+.177\ci{.103}{.254}$ & .492 & \textbf{.711} & $+.219\ci{.114}{.322}$\\
\bottomrule
\end{tabular*}
\caption{Forecasts for the first and second cuts in each evaluation run. We compare the forecast made on the full response (Original) with the one made after the first cut (Updated). For each drop, we evaluate both forecasts on the same responses (299 on \si and 302 on GEPT E/F). Bold marks the higher AUROC for each cut. The difference favors the forecast made immediately before that cut in all eight runs. Brackets give paired, pointwise 95\% intervals.}
\label{tab:crossruns}
\end{table*}

\paragraph{Constructing successive cuts.}
We first retain approximately 50\% or 75\% of cumulative speech time. We restrict the speech intervals to the retained portion and halve what remains. Each cut uses the eligible internal pause nearest the target. We scale transcript length by the fraction of original speech retained, rounding once, and update word count, sentence count and speaking rate. Training includes truncation forecasts on full responses and copies with a 50\% target. We reserve the 75\% target for evaluation.

Table~\ref{tab:main} includes 300 \si and 303 GEPT E/F responses for truncation. After halving, one response on \si and one on form E lack an eligible pause. We use the same 299 \si and 302 GEPT responses (191 on E and 111 on F) for all comparisons across the two cuts. Starting at 75\% allows a further cut on all 300 \si and 303 GEPT responses. On development form D, 293 responses permit two successive halvings.

\subsection{Forecasts across successive cuts}
To test whether the forecasts distinguish successive drops, we evaluate each forecast against both outcomes (Table~\ref{tab:crossruns}). The forecast made after the first cut serves as a retrospective comparison for the first drop. For the second drop, both forecasts precede the intervention. Across the eight evaluation runs, the original forecast leads by .177--.444 AUROC for the first drop and the updated forecast leads by .076--.382 for the second.

\begin{table*}[t]
\centering
\setlength{\tabcolsep}{2pt}
\begin{tabular*}{\linewidth}{@{\extracolsep{\fill}}llcccccc@{}}
\toprule
 & & & \multicolumn{3}{c}{AUROC} & \multicolumn{2}{c}{Gain in AUROC for the updated forecast}\\
\cmidrule(lr){4-6}\cmidrule(lr){7-8}
Data & Model & Start & Original & F & Updated & vs.\ Original & vs.\ F\\
\midrule
\si & Qwen & 50\% & .518 & .619 & \textbf{.860} & $+.342\ci{.274}{.408}$ & $+.241\ci{.173}{.306}$\\
 & Phi-4 & 50\% & .517 & .748 & \textbf{.835} & $+.318\ci{.257}{.382}$ & $+.087\ci{.031}{.142}$\\
GEPT E/F & Qwen & 50\% & .599 & .651 & \textbf{.787} & $+.188\ci{.109}{.264}$ & $+.136\ci{.054}{.214}$\\
 & Phi-4 & 50\% & .524 & .677 & \textbf{.690} & $+.166\ci{.087}{.247}$ & $+.013\ci{-.056}{.079}$\\
\midrule
\si & Qwen & 75\% & .766 & .564 & \textbf{.900} & $+.135\ci{.092}{.179}$ & $+.336\ci{.272}{.399}$\\
 & Phi-4 & 75\% & .673 & .696 & \textbf{.830} & $+.158\ci{.108}{.211}$ & $+.134\ci{.075}{.197}$\\
GEPT E/F & Qwen & 75\% & .724 & .592 & \textbf{.792} & $+.068\ci{.027}{.110}$ & $+.200\ci{.138}{.264}$\\
 & Phi-4 & 75\% & .655 & .604 & \textbf{.661} & $+.006\ci{-.043}{.052}$ & $+.057\ci{.001}{.116}$\\
\midrule
GEPT D & Qwen & 50\% & .613 & .642 & \textbf{.819} & $+.206\ci{.145}{.268}$ & $+.177\ci{.117}{.241}$\\
\bottomrule
\end{tabular*}
\caption{Predicting the effect of halving the remaining speech. Start gives the target fraction retained before halving. We average AUROCs over seeds 42 and 44. F uses the updated feature table and an indicator of prior truncation. Bold marks the higher of the two forecast AUROCs. The final two columns compare the updated forecast with the original forecast and F before rounding, with paired, pointwise 95\% intervals. The first four rows correspond to Table~\ref{tab:second}. The last row reports the separate development result on GEPT~D.}
\label{tab:cutmeans}
\end{table*}

We resample responses 2,000 times within each split or GEPT form, keeping the two forecasts, the prediction from F and the outcome paired across seeds. We compute AUROC separately on E and F, weight by eligible response counts and average the two seeds equally. We report pointwise percentile intervals.

\paragraph{Discrimination within a response.}
For Figure~\ref{fig:cross}b, we select responses for which exactly one of the two cuts lowers the score by at least 0.50 points. For Qwen, the qualifying cut receives the higher probability in 131/149 and 137/163 pairs for seeds 42 and 44, respectively. For Phi-4 the counts are 160/173 and 154/175. There are no ties. The four proportions average 88.1\% (95\% CI [85.3\%, 90.8\%]). Giving equal weight to cases in which only the first or only the second cut qualifies yields 86.5\% (95\% CI [82.3\%, 90.2\%]). For each bootstrap sample we repeat the selection separately for each scorer.

\paragraph{Predicting the second drop from updated features.}
Table~\ref{tab:second} uses the classifiers from Table~\ref{tab:main}, trained on 1,483 original and 1,473 half-length inputs on \si and 694 of each on GEPT. They receive the features available after the first cut, including revised word and sentence counts, speaking rate and an indicator of prior truncation. Both versions of each training response share a validation fold. All methods predict the same $M_1$ event (Tables~\ref{tab:cutmeans} and~\ref{tab:allseeds}).

\begin{table*}[t]
\centering
\setlength{\tabcolsep}{3pt}
\begin{tabular*}{\linewidth}{@{\extracolsep{\fill}}llcrrrcccc@{}}
\toprule
Data & Model & Start & Seed & $n$ & Events & Original & Updated & Gain [95\% CI] & F\\
\midrule
\si & Qwen & 50\% & 42 & 299 & 118 & .522 & .849 & $+.327\ci{.250}{.402}$ & .631\\
 &  & 50\% & 44 & 299 & 148 & .514 & .872 & $+.358\ci{.280}{.432}$ & .607\\
 & Phi-4 & 50\% & 42 & 299 & 104 & .561 & .815 & $+.254\ci{.181}{.328}$ & .700\\
 &  & 50\% & 44 & 299 & 81 & .472 & .854 & $+.382\ci{.302}{.467}$ & .795\\
GEPT E/F & Qwen & 50\% & 42 & 302 & 259 & .516 & .815 & $+.300\ci{.177}{.418}$ & .666\\
 &  & 50\% & 44 & 302 & 227 & .682 & .758 & $+.076\ci{.005}{.147}$ & .635\\
 & Phi-4 & 50\% & 42 & 302 & 179 & .556 & .669 & $+.113\ci{.017}{.205}$ & .643\\
 &  & 50\% & 44 & 302 & 233 & .492 & .711 & $+.219\ci{.114}{.322}$ & .712\\
\midrule
\si & Qwen & 75\% & 42 & 300 & 117 & .786 & .886 & $+.100\ci{.052}{.155}$ & .588\\
 &  & 75\% & 44 & 300 & 144 & .746 & .914 & $+.169\ci{.119}{.219}$ & .541\\
 & Phi-4 & 75\% & 42 & 300 & 148 & .696 & .838 & $+.142\ci{.085}{.203}$ & .674\\
 &  & 75\% & 44 & 300 & 128 & .649 & .823 & $+.174\ci{.114}{.234}$ & .719\\
GEPT E/F & Qwen & 75\% & 42 & 303 & 219 & .690 & .776 & $+.086\ci{.031}{.141}$ & .608\\
 &  & 75\% & 44 & 303 & 178 & .758 & .807 & $+.049\ci{-.001}{.101}$ & .576\\
 & Phi-4 & 75\% & 42 & 303 & 157 & .679 & .690 & $+.011\ci{-.055}{.072}$ & .585\\
 &  & 75\% & 44 & 303 & 183 & .630 & .632 & $+.002\ci{-.063}{.065}$ & .623\\
\midrule
GEPT D & Qwen & 50\% & 42 & 293 & 246 & .496 & .871 & $+.375\ci{.282}{.472}$ & .698\\
 &  & 50\% & 44 & 293 & 172 & .729 & .766 & $+.038\ci{-.028}{.103}$ & .586\\
\bottomrule
\end{tabular*}
\caption{Forecasts and classifier performance by seed. For each starting fraction in Table~\ref{tab:cutmeans}, the Events column counts responses for which halving the remaining speech lowers the score by at least the specified threshold. Original, Updated and F predict the same event. Gain is the paired AUROC difference (Updated minus Original) before rounding. The last two rows report the development results.}
\label{tab:allseeds}
\end{table*}

\paragraph{Starting at 75\% of the original speech.}
At this starting length, updated forecasts exceed F by .336 and .134 AUROC for Qwen and Phi-4 on \si and by .200 and .057 on GEPT E/F. For Qwen on GEPT, the gains over reusing the original forecast are $+.050\ci{-.003}{.102}$ on~E and $+.098\ci{.023}{.164}$ on~F.

\paragraph{Sensitivity to position encoding.}
For Phi-4 on GEPT E/F we repeat the comparison within the position groups of Section~\ref{supp:joint-position}, using the decision position of the updated forecast. After the first halving, all 302 responses enter the comparison. The updated AUROC is .679 and the gain over the original forecast is $+.187\ci{.086}{.287}$. At the 75\% starting point, 22 responses on form F fall in a group with fewer than five examples of one outcome. On the remaining 281 responses, the corresponding estimates are .647 and $+.004\ci{-.043}{.051}$.

\subsection{Changing the evidence available to the scorer}
\paragraph{Feature-table substitution.}
For Table~\ref{tab:swap}, we use the same responses as for truncation in Table~\ref{tab:main}.
We rank responses by speaking rate within the \si evaluation split
($n=300$) and separately within GEPT forms E ($n=192$) and F ($n=111$),
breaking ties by input order. We exchange tables between opposite ranks.
On form F, the three middle responses exchange tables cyclically so that
each receives a different response's measurements.

We keep the recipient's recording and transcript at each stage. Before
truncation we supply the donor's original table, and after truncation
we supply that donor's updated table. We compare the rankings of measured
drops and forecasts across the two table conditions. To identify which
response the forecast follows, we also correlate it with the donor's
original forecast. We compute AUROC using the forecast and measured drop
under substitution (Table~\ref{tab:donors}).

\begin{table*}[t]
\centering
\setlength{\tabcolsep}{5pt}
\begin{tabular*}{\linewidth}{@{\extracolsep{\fill}}llrrrrr@{}}
\toprule
& & & & \multicolumn{2}{c}{Forecast $\rho$} & \\
\cmidrule(lr){5-6}
Data & Model & Seed & Drop $\rho$ & Recipient & Donor & AUROC \\
\midrule
\si & Qwen & 42 & .978 & .995 & $.128$ & .897 \\
 &  & 44 & .980 & .985 & $-.016$ & .894 \\
 & Phi-4 & 42 & .918 & .969 & $-.002$ & .905 \\
 &  & 44 & .955 & .953 & $.041$ & .840 \\
\midrule
GEPT E/F & Qwen & 42 & .884 & .937 & $-.271$ & .729 \\
 &  & 44 & .917 & .980 & $.006$ & .816 \\
 & Phi-4 & 42 & .939 & .990 & $-.130$ & .795 \\
 &  & 44 & .905 & .959 & $-.136$ & .726 \\
\bottomrule
\end{tabular*}
\caption{Truncation under feature-table substitution by seed.
Drop $\rho$ compares measured drops with and without substitution.
The two forecast correlations compare the forecast under substitution
with the original forecasts for the recipient and donor, respectively.
All correlations are Spearman's $\rho$. GEPT estimates weight forms by
their eligible response counts. Table~\ref{tab:swap} averages the two seeds.}
\label{tab:donors}
\end{table*}

We pair original and substituted inputs on the same GPU type for each
scorer. For Phi-4 on GEPT, we rescore both conditions on RTX~4090 GPUs.
For the other comparisons we use H200 GPUs.

\paragraph{Pitch forecasts after truncation.}

For Table~\ref{tab:pitchupdate} on the \si evaluation split, we flatten the pitch of each current recording and compare its score with that of a resynthesis preserving the current contour. A drop of at least 0.05 points defines the event. Each pair shares the same transcript, measurements and duration. We evaluate both the original and recomputed pitch forecasts against this event. Qwen receives pitch supervision only on full-length recordings.

Of 297 responses passing the original pitch checks, 289 meet the criteria in all conditions. We use these 289 for both Qwen seeds. In seed order, updated AUROCs are .634 and .679 after table substitution, .655 and .655 after one cut and .713 and .710 after two. The paired AUROC gains in Table~\ref{tab:pitchupdate} are $+.005\ci{-.010}{.019}$ after substitution, $+.026\ci{-.008}{.060}$ after one cut and $+.092\ci{.044}{.137}$ after two (95\% intervals). We compute the differences between gains within each paired bootstrap sample. Using all eligible pairs in each condition gives mean updated AUROCs of .654 ($n=297$), .650 ($n=296$) and .713 ($n=290$), respectively.

\newpage
\null\newpage
\section{Example input and output}
\label{sec:example}

We illustrate \method with a new question and a response synthesized using Flite (voice \texttt{slt}). The Qwen scorer trained on \si (seed~42) uses the GEPT rubric with the \si score range. Feature percentiles (e.g., p95) refer to the \si training set. Before hearing any edit, the scorer selects the most likely grade and then the more likely statement in each pair (Section~\ref{sec:verification}).

\paragraph{System prompt.}
Assess this spoken response to a GEPT intermediate picture-description task. Use the question and, when supplied, the picture to judge relevance and completeness. Listen for intelligible pronunciation, fluency, vocabulary, grammatical control, and coherent organization. Assign an overall score from 2.0 to 5.5: 1 means very limited communication, 2 means partial communication with frequent breakdowns, 3 means generally understandable but uneven communication, 4 means clear and effective communication with minor weaknesses, and 5 means consistently clear, fluent, well-developed communication. Use half-point increments for intermediate performance. Output the score with one decimal on the first line, then explain the rating on the next line.

\paragraph{User input.}
The chart shows how students travel to school. Describe the main differences between the three groups.

\noindent\emph{[Audio]}

\newpage
\noindent\textbf{[Features]}\par
\noindent Feature columns: duration(sec), wpm, total\_\allowbreak{}num\_\allowbreak{}word, num\_\allowbreak{}sentence, num\_\allowbreak{}long\_\allowbreak{}silence, mean\_\allowbreak{}long\_\allowbreak{}silence, num\_\allowbreak{}silence, mean\_\allowbreak{}silence, uh\_\allowbreak{}count, confidence\_\allowbreak{}score.\par
\noindent Automatic speech measurements: duration 16.0 s (p0); speaking rate 2.37 words/s (p95); words 38 (p2); sentences 4 (p31); long silences 2 (p0) (mean 1.05 s (p89)); silences 6 (p0) (mean 0.82 s (p94)); filled pauses (uh) 0 (p49); ASR confidence 0.83 (p83).

\medskip
\noindent\textbf{[Transcript]}\par
\noindent Taking the bus is the most common way to get to school. 50\% of students take the bus. 30\% walk, and 20\% ride a bike. So the bus carries as many students as the other two groups combined.

\medskip
\noindent\textbf{Selected grade and counterfactual statements}\par
\smallskip
\noindent 4.0\par
\smallskip
\noindent\textbf{Pause effect:} removing the pauses inside the response would not raise the score by 0.05 or more.\par
\smallskip
\noindent\textbf{Length effect:} cutting off the second half of the response would lower the score by 0.50 or more.\par
\smallskip
\noindent\textbf{Intonation effect:} flattening the pitch of the response would not lower the score by 0.05 or more.\par
\smallskip
\noindent\textbf{Speech-rate effect:} slowing the speech of the response to 0.6 times its speed would lower the score by 0.15 or more.\par

\end{document}